# ID–Tucker–FFT Accelerated Volume Integral Equation Solver for 2D $\mathrm{TM_z}$ Scattering

Arda Yalcinkaya[*], Xiaofan Jia[*], Yang Liu, Theng Huat Gan, and Abdulkadir C. Yucel

***Abstract*—This paper presents an acceleration scheme combining tensor decomposition and fast Fourier transform (FFT) applied to the rapid iterative solution of two-dimensional volume integral equations (VIEs) in the high-frequency regime. The proposed framework relies on a single-level partitioning of the method of moments matrix into admissible and inadmissible blocks and stores each admissible block interaction as a four-dimensional array. During the iterative solution, matrix-vector multiplications (MVMs) involving inadmissible blocks are accelerated by FFT, while tensor-vector multiplications (TVMs) involving admissible blocks are accelerated by the interpolative-decomposition Tucker (ID–Tucker) algorithm. The ID–Tucker–FFT accelerated VIE solver is applied to $\mathbf{TM_z}$ scattering problems discretized on pixelized uniform grids. Our complexity analysis and numerical experiments show that the ID–Tucker method exhibits asymptotically $\mathcal{O}(N)$ setup time and memory requirement for storing the compressed operator, which scale only as $\mathcal{O}(N^{0.5})$ and $\mathcal{O}(N^{0.75})$, respectively, in practical regimes, and $\mathcal{O}(N^{1.5})$ TVM cost for fully occupied domains. Moreover, the ID–Tucker method can efficiently analyze sparse geometrical structures as opposed to an FFT-only acceleration scheme requiring the discretization of the entire computation domain, with up to 771× less memory and 12× less MVM time. For an indoor wireless channel characterization simulation, ID–Tucker–FFT achieves 65× and 52× memory reduction and 4.8× and 5.3× speedups compared with FFT-only and singular value decomposition-FFT acceleration schemes, respectively. Moreover, ID-Tucker-FFT removes a major storage barrier to trillion-unknown electromagnetic simulations, demonstrating that the interaction operator for a 6.6 trillion unknown problem can be constructed on a single workstation.**

## I. INTRODUCTION

VOLUME integral equation (VIE)-based solvers are widely used in electromagnetic (EM) analysis of complex systems, including optical system modeling, wireless channel characterization, bio-electromagnetics, and geophysical remote sensing [1-3]. These solvers discretize VIE using $N$ basis functions, resulting in a linear system of equations with a dense $N \times N$ Method of Moment (MoM) matrix. This linear system can be solved with factorization-based direct solvers, Krylov-subspace-based iterative solvers, or approximate factorization-based preconditioned iterative solvers [4]. Conventionally, direct solvers require an $\mathcal{O}(N^3)$ computational cost to compute the factorization (e.g., LU or matrix inverse), and iterative solvers require an $\mathcal{O}(N^2)$ computational cost for the matrix vector multiplications (MVMs) per iteration. These prohibitively expensive costs, particularly for large systems, have motivated the development of a variety of fast algorithms to reduce both the asymptotic complexities and their prefactors, which are briefly reviewed as follows.

Fast direct solvers and factorization-based preconditioners for VIEs include Huygens’ equivalence principle-based algorithms with $\mathcal{O}(N^{1.5})$ complexity [5, 6], low-rank matrix compression or skeletonization algorithms with $\mathcal{O}(N)$ complexity for low-frequency to medium-frequency EM analyses [7-12], and butterfly compression algorithms with $\mathcal{O}(N^{1.5} \log N)$ complexity for high-frequency EM analyses [2]. Despite these developments in fast algorithms, $\mathcal{O}(N)$ -complexity direct solvers for high-frequency VIEs remain a challenging research topic. On the other hand, fast MVM-based iterative solvers for VIEs have been well-established. These include multilevel fast multipole methods (FMMs) [13, 14], fast Fourier transform (FFT)-based algorithms [15-18], low-rank compression algorithms [19, 20], and hierarchical matrices [21, 22]. Although these algorithms can attain up to $\mathcal{O}(N)$ complexity for all frequency ranges, they still suffer from several limitations. Specifically, FMMs rely on analytical expansion of the Green’s function, and are therefore not kernel independent; FFT methods operate on a uniform grid of the entire computational domain, hence remain suboptimal for sparse or multiscale geometries; low-rank matrix compression, although not suffering from the aforementioned two limitations, can exhibit large prefactors as it does not exploit the translational invariance property of free-space Green’s functions. In this paper, we consider fast MVM algorithms for VIEs based on tensor compression, which is a class of kernel-independent techniques, and can exploit geometry sparsity and translational invariance at the same time.

Tensor compression techniques such as tensor train (TT) [23], butterfly tensor [24], Tucker [25] and ID-Tucker [24] have been applied in direct and iterative solvers for static and quasi-static VIEs (particularly for the voxelized geometries). (1) Tensor train (TT) compression-based solvers [1, 26, 27, 28] can achieve sublinear complexity during the setup phase for static to quasi-static VIEs but can suffer from significant increases in memory usage and computational cost during the MVM operation. (2) Butterfly tensor-based high-frequency VIE solvers can achieve linear setup and MVM complexity [29] but only outperform other compression techniques when $N$ is sufficiently large. (3) Tucker compression has a much simpler

Manuscript received June 12, 2026 (*Corresponding author: Abdulkadir C. Yucel.*) A. Yalcinkaya, X. Jia, and A. C. Yucel are with the School of Electrical and Electronic Engineering, Nanyang Technological University, Singapore 639798 (e-mails: {e240224, xiaofan002}@e.ntu.edu.sg, and acyucel@ntu.edu.sg). Y. Liu is with Applied Mathematics and Computational Research Division, Lawrence Berkeley National Laboratory, Berkeley, CA 94720 USA (e-mail: liuyangzhuan@lbl.gov). Theng Huat Gan is with National University of Singapore, Singapore 117411 (e-mail: thenghuat@nus.edu.sg). *(Arda Yalcinkaya and Xiaofan Jia contributed equally to this work.)*

format than TT and butterfly tensor but has only been considered for static and quasi-static VIE solvers [16, 17, 30].

Among them, a hybrid algorithm called ID–Tucker–FFT has been recently developed for 3D magneto-quasi-static VIEs [30]. This algorithm leverages ID-Tucker for admissible blocks and FFT for inadmissible blocks of a single-level block partitioning of the MoM matrix. The admissible blocks, representing well-separated quasi-static Green's function interactions between two non-empty groups, are reshaped into higher-order tensors. ID-Tucker compression of these tensors can exploit the translational invariance of the Green's function and exhibit small, approximately constant tensor ranks. Moreover, ID-Tucker relies on efficient proxy selection strategies for the unfolding matrices of these tensors to achieve fast compression. On the other hand, the inadmissible blocks are still handled by FFT. Given that ID-Tucker compression and FFT precomputation are only applied to a small number of unique blocks, ID-Tucker-FFT exhibits significant memory and computational savings compared with FFT-based, matrix compression-based, or tensor compression-based schemes.

In this work, the ID–Tucker–FFT scheme is extended to accelerate MVMs for 2D high-frequency VIEs. The key difference between quasi-static and high-frequency VIEs is that the Tucker ranks for the latter do not remain as a small constant when $N$ increases. To address this challenge, the contributions of this study are threefold: (i) a proxy selection strategy that maintains efficiency and accuracy in the high-frequency regime, with proxy points and counts fixed from the group geometry and the electrical size for the prescribed compression tolerance; (ii) a comprehensive complexity analysis showing that, for fully occupied square domains, the setup cost and the memory requirement (i.e., the storage of the compressed operator) of the ID–Tucker–FFT scheme scale asymptotically as $\mathcal{O}(N)$, with $\mathcal{O}(N^{0.5})$ setup and $\mathcal{O}(N^{0.75})$ memory growth in practical regimes, while its tensor vector multiplication (TVM) cost scales as $\mathcal{O}(N^{1.5})$, and (iii) application of the ID–Tucker–FFT scheme to the 2D $\mathrm{TM_z}$ scattering problems through representative numerical examples, including a photonic-crystal waveguide, an optical lens, and indoor wireless channel characterization, demonstrating the predicted scaling, accuracy, and efficiency. The numerical results further demonstrate that (1) ID–Tucker–FFT significantly outperforms other schemes, including FFT-only and other hybrid matrix compression algorithms, in terms of setup time and memory requirements; (2) for sparse geometries, ID–Tucker–FFT scheme outperforms the FFT algorithm for problems involving up to $N = 10^8$, despite its $\mathcal{O}(N^{1.5})$ MVM complexity; and (3) ID-Tucker-FFT can represent and store the kernels for $6.6 \times 10^{12}$ unknowns for a dielectric plate in a single workstation in practical time and memory.

The rest of this paper is organized as follows. Section II introduces the VIE formulation, describes the ID–Tucker–FFT acceleration scheme with the proposed proxy selection strategy, and presents the complexity analysis. Section III presents numerical results, including validation against the Mie series solution and several real-world examples: a photonic crystal waveguide bend, an optical lens configuration, and indoor channel characterization. Section IV concludes the paper.

## II.FORMULATION

Throughout this paper, italic letters (e.g. $x, E$) denote scalar quantities; bold uppercase letters (e.g. $\mathbf{J}$) denote vectors; bold uppercase letters with an overbar (e.g. $\bar{\mathbf{Z}}$) denote matrices; and bold italic uppercase mathematical script (e.g. $\boldsymbol{\mathcal{A}}$) denote tensors/n-dimensional arrays. Sets are also indicated with italic uppercase Greek letters (e.g. $\varOmega$).

### *A. VIE and MoM Discretization*

This subsection explains the VIE formulation and discretization involving a $z$ −invariant infinite structure $\mathrm{V}$ with an arbitrary-shaped cross-section $\mathrm{S}$ and space-dependent relative permittivity $\epsilon_r(x, y)$, residing in free-space with permittivity $\epsilon_0$, permeability $\mu_0$, and intrinsic impedance $\eta = \sqrt{\mu_0/\epsilon_0}$. Consider a $\mathrm{TM_z}$ time-harmonic incident E-field $E_z^{inc}(x, y)$ propagating through the medium with angular frequency $\omega$ and wavenumber $k = \omega\sqrt{\mu_0\epsilon_0}$ and wavelength $\lambda = 2\pi/k$. A time dependence $e^{j\omega t}$ is assumed and suppressed throughout this paper; accordingly, a lossy medium is characterized by a complex relative permittivity $\epsilon_r = \epsilon_r' - j\epsilon_r''$ with $\epsilon_r'' \geq 0$. By invoking the volume equivalence principle, the cross-section of the dielectric structure is replaced by equivalent polarization currents, which are defined as $J_z(x, y) = j\omega\epsilon_0[\epsilon_r(x, y) - 1]E_z(x, y)$; here $E_z(x, y)$ denotes the total E-field. Then the VIE can be written as

$$
\begin{aligned}
E_z^{inc}(x, y) = \frac{J_z(x, y)}{j\omega\epsilon_0(\epsilon_r(x, y) - 1)} \\
+ j\omega\mu_0 \int_{\mathrm{S}} G_0(kR) J_z(x', y')\, \mathrm{d}x'\mathrm{d}y',
\end{aligned} \tag{1}
$$

where $G_0(kR) = -0.25j * H_0^{(2)}(kR)$ and $R = \sqrt{(x - x')^2 + (y - y')^2}$. Here $G_0(\cdot)$ represents the Green's function, $H_0^{(2)}(\cdot)$ denotes the zero-order Hankel function of the second kind, $(x, y)$ and $(x', y')$ represent the coordinates of the observation and source points, respectively. To solve (1), in this study, the computational domain enclosing $\mathrm{S}$ is divided into $N_t = N_x N_y$ uniform rectangular cells (pixels) with $\Delta x \times \Delta y$, as shown in Fig. 1. Assume $\Delta x = \Delta y$ without loss of generality, and there exist $N \leq N_t$ nonempty cells occupied by $\mathrm{S}$. The unknown polarization current density $J_z$ on non-empty cells is approximated using pulse basis functions $\chi_n(\cdot)$ as

$$
J_z(x, y) \approx \sum_{n=1}^{N} j_n \chi_n(x, y) \tag{2}
$$

where $j_n$ is the unknown polarization current coefficient associated with (non-empty) cell $n$. Replacing (2) in (1) and applying point matching at cell centers yields a $N \times N$ linear system as,

$$
\mathbf{E} = \bar{\mathbf{Z}} * \mathbf{J}, \tag{3}
$$

where $\mathbf{J}$ is the vector storing the unknown current coefficients, and $\mathbf{E}$ is the vector holding the incident E-field values at cell centers. The entries of the MoM matrix $\bar{\mathbf{Z}}$ are

$$
Z_{mn} = \begin{cases}
\dfrac{\eta\pi a_m}{2} H_1^{(2)}(ka_m) - \dfrac{j\eta\epsilon_{rm}}{k(\epsilon_{rm} - 1)}, & m = n \\
\dfrac{\eta\pi a_n}{2} J_1(ka_n) H_0^{(2)}(kR_{mn}), & m \neq n
\end{cases} \tag{4}
$$

where $J_1(\cdot)$ denotes the Bessel function of order one and $H_1^{(2)}(\cdot)$ represents the first-order Hankel function of the second kind. $R_{mn} = \sqrt{(x_m - x_n)^2 + (y_m - y_n)^2}$, $(x_n, y_n)$ and $(x_m, y_m)$ are the centers of source cell $n$ and observer cell $m$, respectively. $a_n$ and $a_m$ denote the radii of circles that have the same area with the cells $n$ and $m$, respectively, and $\epsilon_{rm}$ is the relative permittivity of the cell $m$. The entries of the $\mathbf{E}$, $E_m$, $m = 1, \ldots, N$, are determined by the type of incident field used to illuminate the structure. For example, for a Gaussian beam, those can be computed via

$$E_m = E_0 e^{-\left(\frac{u}{w_0}\right)^2 - jks}, \tag{5}$$

where $s = (x_m - x_0)\cos\phi + (y_m - y_0)\sin\phi$, $u = -(x_m - x_0)\sin\phi + (y_m - y_0)\cos\phi$, $w_0$: beam waist, $\phi$: beam propagation angle, $(x_0, y_0)$: beam waist center, and $E_0$: amplitude.

Once the solution to (3) is obtained, the scattered field at any location can be computed using $\mathbf{J}$ [4]. In this paper, we solve (3) via iterative solvers, requiring MVM of the MoM matrix $\bar{\mathbf{Z}}$ with a trial solution vector in each iteration. The computational cost and memory requirement of each MVM scale with $\mathcal{O}(N^2)$ and can be reduced to $\mathcal{O}(N_t \log N_t)$ and $\mathcal{O}(N_t)$ using the FFT-acceleration method, respectively. Here, the memory requirement $\mathcal{O}(N_t)$ is attributed to the storage of the circulant matrix of sizes $\mathcal{O}(N_x) \times \mathcal{O}(N_y)$. Therefore, despite FFT being an efficient algorithm to perform the MVM when the computation domain contains mostly non-empty cells of uniform sizes, it has certain limitations:

(i) If there are many air pixels (i.e., cells not occupied by the structure) in the computational domain, the memory requirement $\mathcal{O}(N_t)$ becomes suboptimal.

(ii) If scatterers are discretized with multiple regions of different pixel sizes, the FFT algorithm cannot be applied.

To address these issues, this paper proposes a tensor compression-based acceleration method, ID-Tucker-FFT, for efficient solution of VIEs in the high-frequency regime.

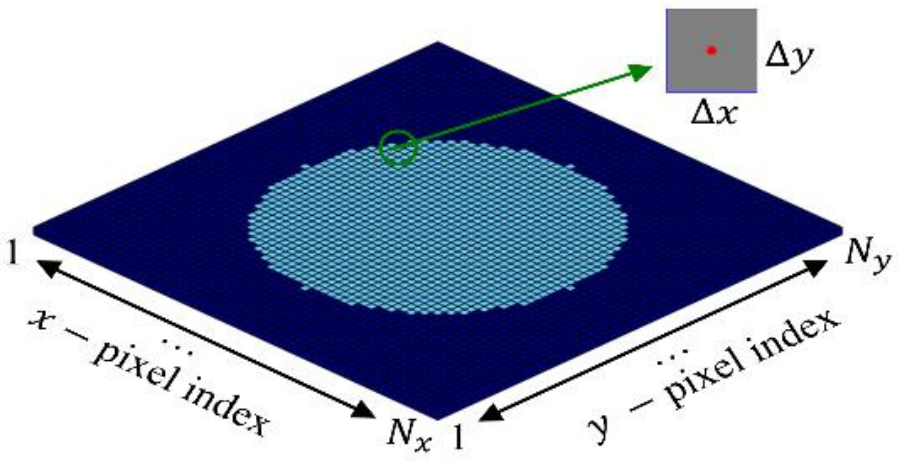

Fig. 1. Discretized infinite cylinder cross section with pixels of size $\Delta x \times \Delta y$, and total number of pixels $N_x \times N_y$.

## *B. ID-Tucker-FFT-based Iterative Solver*

The ID-Tucker-FFT algorithm is a hybrid acceleration method that partitions the MoM matrix into well-separated and close-by interaction blocks, whose associated MVMs are accelerated separately by ID-Tucker compression and FFT. As the ID-Tucker compression is only applied to interactions between non-empty blocks, and FFT only needs to store circulant matrices associated with close-by interactions, the ID-Tucker-FFT method doesn’t suffer from the aforementioned limitations of the FFT-only acceleration method.

Consider the example of Fig. 1 with $N_t$ pixels. The $N_t$ pixels are partitioned into $G$ nonempty groups, each with $B = b_x \times b_y$ pixels. For any pair of groups $(\alpha, \beta)$, let $\bar{\mathbf{Z}}_{\alpha\beta} \in \mathbb{C}^{B \times B}$ denote the MoM submatrix mapping currents in source group $\beta$ to fields in observation group $\alpha$. The block $\bar{\mathbf{Z}}_{\alpha\beta}$ is classified as an *admissible* block (or submatrix) if the two groups are not touching or overlapping with each other, i.e., $d(\alpha, \beta) > \Delta x \sqrt{b_x^2 + b_y^2}$ where $d(\alpha, \beta)$ is the distance between the group centers; otherwise, the block is classified as an *inadmissible* block. It should be noted that the source and observation groups can have different numbers of pixels, while those are selected as the same in this study for the sake of simplicity, without loss of generality.

### *a. ID-Tucker Compression for Admissible Blocks*

Each admissible block $\bar{\mathbf{Z}}_{\alpha\beta}$ is reshaped into a 4D array $\boldsymbol{\mathcal{Z}}_{\alpha\beta} \in \mathbb{C}^{b_x \times b_y \times b_x \times b_y}$ as shown in Fig. 2, and we use Tucker decomposition to compress $\boldsymbol{\mathcal{Z}}_{\alpha\beta}$. To explain the Tucker decomposition, let $\boldsymbol{\mathcal{A}} \in \mathbb{C}^{I_1 \times I_2 \times I_3 \times I_4}$ be a 4D array with size $I_n$ in the $n^{th}$ dimension. Also, let $\bar{\mathbf{A}}_{(n)} \in \mathbb{C}^{I_n \times \Pi_{m \neq n} I_m}$ denote mode-$n$ unfolding, $\times_n$ denote mode-$n$ tensor-matrix product, and $\| \cdot \|_F$ denote Frobenius norm. Tucker decomposition with multilinear rank $\mathbf{r} = (r_1, r_2, r_3, r_4)$ is $\boldsymbol{\mathcal{A}} \approx \boldsymbol{\mathcal{G}} \times_1 \bar{\mathbf{U}}_1 \times_2 \bar{\mathbf{U}}_2 \times_3 \bar{\mathbf{U}}_3 \times_4 \bar{\mathbf{U}}_4$ where $\bar{\mathbf{U}}_n \in \mathbb{C}^{I_n \times r_n}$ are factor matrices with orthonormal columns and $\boldsymbol{\mathcal{G}} \in \mathbb{C}^{r_1 \times r_2 \times r_3 \times r_4}$ is the core tensor, as shown in Fig. 3.

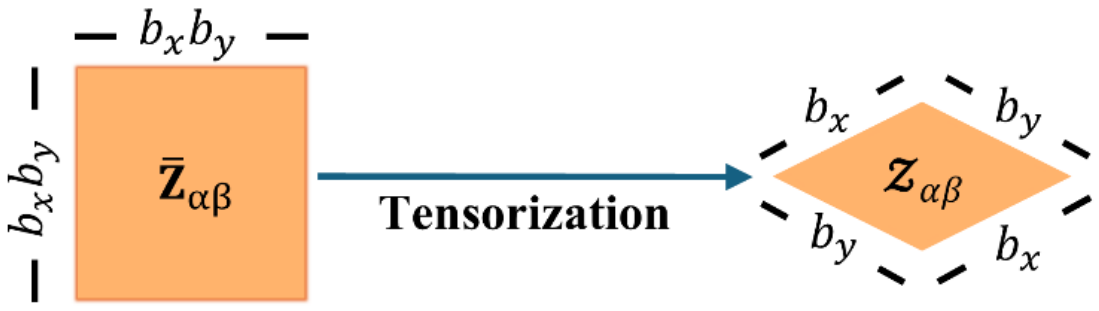

Fig. 2. Tensorization of the submatrix $\bar{\mathbf{Z}}_{\alpha\beta}$ into $\boldsymbol{\mathcal{Z}}_{\alpha\beta}$.

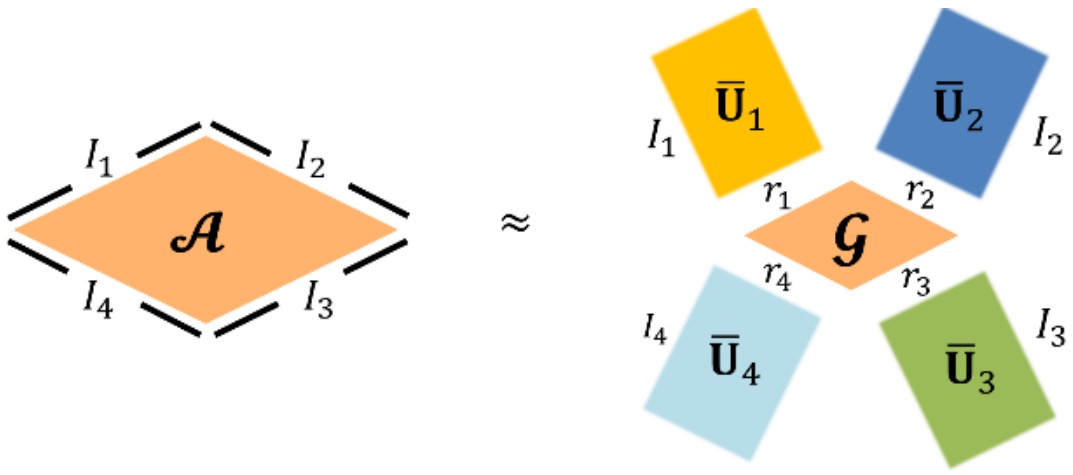

Fig. 3. Tucker decomposition with multilinear rank $(r_1, r_2, r_3, r_4)$.

The multilinear ranks are determined by a prescribed compression tolerance $\epsilon$ such that

$$\frac{\| \boldsymbol{\mathcal{A}} - \boldsymbol{\mathcal{G}} \times_1 \bar{\mathbf{U}}_1 \times_2 \bar{\mathbf{U}}_2 \times_3 \bar{\mathbf{U}}_3 \times_4 \bar{\mathbf{U}}_4 \|_F}{\| \boldsymbol{\mathcal{A}} \|_F} \leq \epsilon \tag{6}$$

For admissible blocks $r_n \ll I_n$ which results in compression of the original tensor. The *compression ratio* is defined as the ratio between the total number of entries in the original tensor and those in its compressed representation. For the tensor in Fig. 2, the total number of entries is $N_{dense} = b_x^2 \times b_y^2$. For its Tucker decomposition, the core tensor and four factor matrices contribute to the total elements of $N_{Tucker} = \Pi_{n=1}^{4} r_n + \sum_{n=1}^{4} I_n r_n$ ,where $I_1 = I_3 = b_x$ and $I_2 = I_4 = b_y$ for the subtensor $\boldsymbol{\mathcal{Z}}_{\alpha\beta}$.

The classical methods for computing the Tucker decomposition include iterative methods such as alternating least squares (ALS) [31] and orthogonal iteration [32], as well as deterministic algorithms such as the higher-order SVD [25]. However, these algorithms are computationally expensive, especially for large $I_n$ values. To reduce the computational burden, we leverage the ID-Tucker method proposed in [24, 30].

The ID-Tucker method for a 4D array $\boldsymbol{\mathcal{A}}$ is summarized in Algorithm 1 and we refer the readers to [30] for more details. In Algorithm 1, the matrix row ID of a matrix $\overline{\mathbf{X}}$ is $\overline{\mathbf{X}} \approx \overline{\mathbf{T}}\overline{\mathbf{X}}(\Omega,:)$, where $\Omega$ is the skeleton set and $\overline{\mathbf{T}}$ is the interpolation matrix. Importantly, $\Omega$ and $\overline{\mathbf{T}}$ are computed by a QR factorization with column pivoting [33] of a proxy matrix whose $p_n = \mathcal{O}(r_n)$ columns correspond to the proxies of a set $\Gamma$, whose range contains that of $\overline{\mathbf{X}}$ up to the tolerance $\epsilon$, which leads to a CPU complexity of $\mathcal{O}(\sum_{n=1}^{4} I_n r_n^2)$ for ID-Tucker method. The proxies for the high-frequency problem are described in Section II.B.b. It should be emphasized that the tensor $\boldsymbol{\mathcal{A}}$ and its unfolding matrices are never formed explicitly. Consequently, the temporary memory needed for compressing one admissible block is $\mathcal{O}(\Sigma_n I_n p_n + p_1 p_2 p_3 p_4)$, as opposed to the $B^2$ entries of the full tensor.

**Algorithm 1** 4-D ID Tucker

**Inputs**: 4-D tensor $\boldsymbol{\mathcal{A}}$ (only the entries of its skeleton subtensor are evaluated) and tolerance $\epsilon$

**Outputs**: Core tensor $\boldsymbol{\mathcal{G}}$, ranks $r_n$, and factor matrices $\overline{\mathbf{U}}_n$, $n = 1, \ldots, 4$.

**for** *n*=1:4 **do**<br>
 compute the proxy count $p_n$ and the proxies $\Gamma_n$ of mode $n$ (Section II.B.b)<br>
 form the proxy matrix $\overline{\mathbf{V}}_n$ at the proxies $\Gamma_n$ and perform a matrix ID on it [33] to obtain the interpolation matrix $\overline{\mathbf{U}}_n$ and the skeleton index set $\Omega_n$ (Section II.B.b)<br>
 compute QR of interpolation matrix $\overline{\mathbf{U}}_n = \overline{\mathbf{Q}}_n \overline{\mathbf{R}}_n$<br>
**end for**<br>
$\widetilde{\boldsymbol{\mathcal{G}}} = \boldsymbol{\mathcal{A}}(\Omega_1, \Omega_2, \Omega_3, \Omega_4) \Pi_{n=1}^{4} \times_n \overline{\mathbf{R}}_n$.<br>
compute Tucker decomposition of $\widetilde{\boldsymbol{\mathcal{G}}}$ with tolerance $\epsilon$ resulting in $\widetilde{\boldsymbol{\mathcal{G}}} \approx \boldsymbol{\mathcal{G}} \Pi_{n=1}^{4} \times_n \overline{\mathbf{T}}_n$<br>
$r_n = \text{size}\,(\overline{\mathbf{T}}_n, 2)$<br>
update factor matrices: $\overline{\mathbf{U}}_n \leftarrow \overline{\mathbf{Q}}_n \overline{\mathbf{T}}_n$<br>
**Return**

### *b. Proxy Selection Strategy for 2D High-Frequency VIE*

Unlike the quasi-static problem in [30] where a simple proxy selection strategy can be constructed due to constant Tucker ranks, the high-frequency electromagnetic problem considered in this study requires a vastly different proxy selection strategy which is described as follows. For each mode, the matrix ID needs only $p_n$ proxies at which every column of the unfolding can be interpolated. Proxies are placed in three steps: (1) a common phase is removed from all columns, (2) the number of proxies is taken from the rank estimation of the unfolding, and (3) the proxies are placed at Chebyshev points.

*Setting.* With $b_x = b_y = b$, the side length of each block is $h = b\Delta x$. Without loss of generality, the source block $\beta$ is centered at the origin and the observer block $\alpha$ at $(d_x, d_y)$, $d_x, d_y \geq 0$, the components of $d(\alpha, \beta)$ as shown in Fig. 4.

The construction is described for mode 1; the other modes follow in the same way, with the roles of the coordinates exchanged. The proxies of the mode-1 unfolding, whose rows are indexed by the observer coordinate $x$ are denoted as $\Gamma_1$. Each column of the mode-1 unfolding contains the interactions between one fixed source pixel $(x', y')$ in $\beta$ and the $b$ observer pixels along a single row of $\alpha$. Along this row, $y$ is fixed at $y^*$, $x$ runs through the $b$ pixel centers $x_i = d_x - h/2 + (i - 1/2)\Delta x, i = 1, \ldots, b$, in $[d_x - h/2,\ d_x + h/2]$, and the distance to the source pixel is $R(x) = \sqrt{(x - x')^2 + (y^* - y')^2}$.

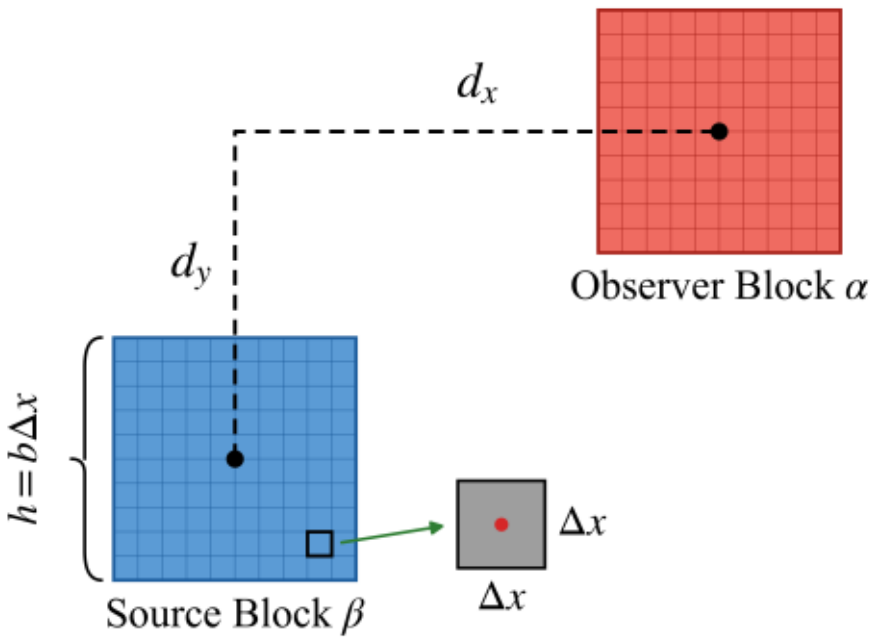

Fig. 4. Setting for the source block $\beta$ and the observer block $\alpha$, with side length $h = b\Delta x$ and center offsets $d_x$ and $d_y$.

*Phase extraction.* At high frequencies, the polynomial interpolation of a highly oscillatory function requires many points. To overcome this problem, the phase term responsible for the oscillations can be extracted before the interpolation. Along a column over the observer block, the phase of $H_0^{(2)}(kR)$ changes with $x$ at the rate $k\, dR/dx$, which differs from column to column through $x'$ and $y - y'$. The common phase term is determined by taking all columns into consideration and taking the average of the largest and the smallest of these rates. At any row at $x$, the rate through the column is $k\rho$ where $k$ is the wavenumber and $\rho$ is,

$$\rho(x, x', y - y') = \frac{dR}{dx} = \frac{x - x'}{\sqrt{(x - x')^2 + (y - y')^2}}.$$

Since $\rho$ decreases with $x'$ and the sign of $x - x'$ does not change along the row, the largest rate is attained at $x' = -h/2$ and $|y - y'| = \max(d_y - h, 0)$. Due to the same reason the smallest rate is at $x' = h/2$ and $|y - y'| = d_y + h$ for $d_x \geq h$, or at $x' = h/2$ and $|y - y'| = \max(d_y - h, 0)$ for $d_x = 0$.

Let $A$ and $B$ denote the corners at which $\rho$ is largest and smallest, respectively, and $R_A(x)$ and $R_B(x)$ the corresponding distances $R(x)$ (Fig. 5). Then $\rho_A$ denotes the largest and $\rho_B$ the smallest rate, respectively. All columns then have rates between $k\rho_B$ and $k\rho_A$, and the reference distance denoted as, $R_{ref}(x) = 0.5[R_A(x) + R_B(x)]$ leaves every column with at most about half of this spread. The phase-extracted function $g(x) = H_0^{(2)}(kR(x))\, e^{jkR_{ref}(x)}$ therefore varies slowly along the row and is interpolated.

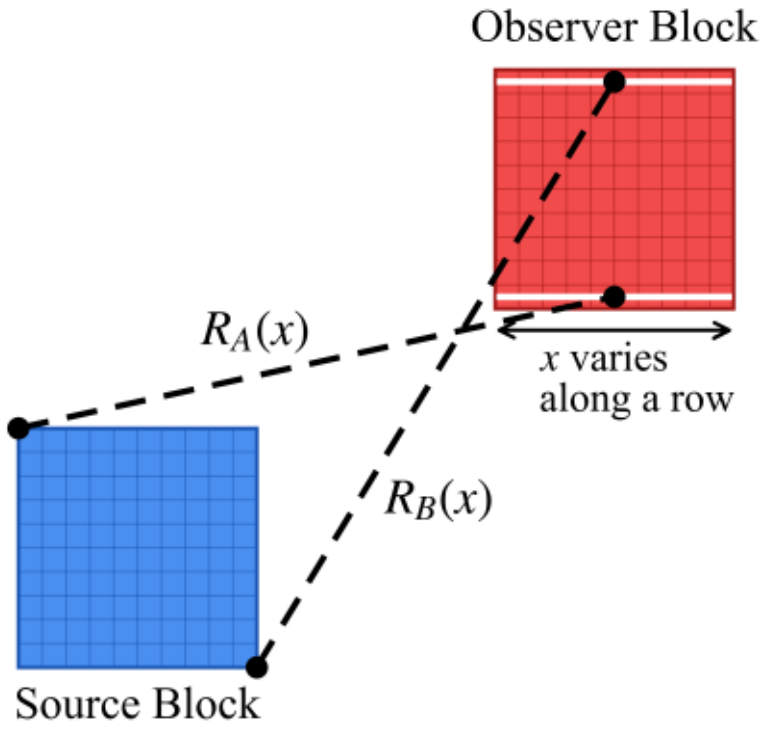

Fig. 5. Phase extraction for two admissible blocks: the distances $R_A(x)$ and $R_B(x)$ from the corners $A$ and $B$ of the source block to the point $x$ moving along a row of the observer block.

*Rank estimation and proxy count.* The number of proxies of mode-1 is chosen as, $p_1 = \min(b, 2(\hat{r}_1 + 1))$, where $\hat{r}_1$ is an estimate of the rank of the mode-1 unfolding. With the corners $A$ and $B$ found in the phase extraction, and the ends $x_s = d_x - 0.5h$ and $x_e = d_x + 0.5h$, let

$$N_{geo} = \frac{1}{\lambda}[R_A(x_e) - R_B(x_e) - R_A(x_s) + R_B(x_s)].$$

Here, $N_{geo}$, the number of wavelengths by which the path difference $R_A - R_B$ changes along the row, is the number of degrees of freedom of the field radiated by one block onto the other, as defined in [34, 35] for fields radiated by bounded sources. Following the eigenvalue distribution of band-limited functions on an interval [36, 37], the rank is estimated heuristically as $N_{geo}$ plus a term proportional to $\ln(1/\epsilon)$ with the coefficient $2/\pi^2$ of [36, 37]. The remaining constants were fitted to exact ranks, which gives

$$\hat{r}_1 = \left\lceil N_{geo} + \frac{2}{\pi^2}\ln(4N_{geo} + 10)\ln\frac{0.1}{\epsilon} \right\rceil.$$

For blocks of $1\lambda$ to $128\lambda$, i.e., of 20 to 1280 pixels per side at $\lambda/10$ and $\lambda/20$, offsets of up to eight block widths and $\epsilon = 10^{-3}$, $\hat{r}_1$ differs from the exact rank by at most one in all 1000 cases predicted. The predictor given above has an easy implementation and provides an accurate enough estimation for the sake of the numerical examples in Section III. In the case of a more generalized case, a $p$ −adaptive selection can be made, where $p_n$ is increased until the accuracy condition holds. This estimate is of the form of the rank model $r_m \simeq c_\epsilon + \kappa\sqrt{B}/q$ used in Section II.C: $N_{geo}$ decreases with the separation $q$ of the groups as $\kappa\sqrt{B}/q$, with a constant $\kappa$, and the term proportional to $\ln(1/\epsilon)$, in which $N_{geo}$ enters only through a slowly varying logarithm, gives the floor $c_\epsilon = \mathcal{O}(\log \epsilon^{-1})$. Interested readers are referred to [38] and [39] for bounds on the error of Chebyshev interpolation with a given number of points and of its phase-extracted form for the Helmholtz kernel.

*Proxies.* The proxies are chosen as, $\Gamma_1 = \{x_\ell^\star = d_x + (h/2)\xi_\ell\}$, $\ell = 1, \ldots, p_1$, with the Chebyshev points of the second kind $\xi_\ell = \cos(\pi(\ell - 1)/(p_1 - 1))$ [38]. $L_\ell(x)$ denotes the Lagrange basis polynomial of these points, evaluated in barycentric form defined in [38]. Interpolating $g$ along the row and restoring the phase writes every column through its values at the proxies, $\overline{\mathbf{A}}_{(1)} \approx \overline{\mathbf{V}}_1 \overline{\mathbf{F}}_1$, where $\overline{\mathbf{F}}_1$ contains the interaction at the proxies. In this implementation $\overline{\mathbf{F}}_1$ is never evaluated, and the proxy matrix $\overline{\mathbf{V}}_1 \in \mathbb{C}^{b \times p_1}$ of Algorithm 1 has the entries

$$\left[\overline{\mathbf{V}}_1\right]_{i\ell} = e^{-jkR_{ref}(x_i)} L_\ell(x_i) e^{jkR_{ref}(x_\ell^\star)}.$$

The right exponential removes the reference phase at the proxy, and the left one restores it at the pixel center, so that $\overline{\mathbf{V}}_1$ depends only on positions. Its row ID [33], computed by QR with column pivoting of $\left(\overline{\mathbf{V}}_1\right)^\dagger$, where $\dagger$ is the transpose operator, gives the skeleton set $\Omega_1$, and $\overline{\mathbf{U}}_1 = \overline{\mathbf{V}}_1 \overline{\mathbf{V}}_1(\Omega_1, :)^{-1}$. Restricting $\overline{\mathbf{A}}_{(1)} \approx \overline{\mathbf{V}}_1 \overline{\mathbf{F}}_1$ to the rows $\Omega_1$ and eliminating $\overline{\mathbf{F}}_1$ gives $\overline{\mathbf{A}}_{(1)} \approx \overline{\mathbf{U}}_1 \overline{\mathbf{A}}_{(1)}(\Omega_1, :)$, so that only the skeleton entries of $\boldsymbol{\mathcal{A}}$ are evaluated in Algorithm 1.

### c. *TVMs with Admissible Blocks*

The MVM of an admissible block $\overline{\mathbf{Z}}_{\alpha\beta} \in \mathbb{C}^{(I_1 I_2 \times I_3 I_4)}$ of $\overline{\mathbf{Z}}$ with the subvector $\mathbf{J}_\beta \in \mathbb{C}^{I_3 I_4}$ of a trial solution vector during each iteration can be recast as the TVM of the ID-Tucker representation of $\boldsymbol{\mathcal{Z}}_{\alpha\beta} \in \mathbb{C}^{I_1 \times I_2 \times I_3 \times I_4}$ with $\mathbf{J}_\beta$. The procedure of TVM is illustrated in Fig. 6 and briefly explained as follows. Note that $\boldsymbol{\mathcal{Z}}_{\alpha\beta}$ is never decompressed and stored as $\boldsymbol{\mathcal{Z}}_{\alpha\beta} \approx \boldsymbol{\mathcal{G}}_{\alpha\beta} \times_1 \overline{\mathbf{U}}_1 \times_2 \overline{\mathbf{U}}_2 \times_3 \overline{\mathbf{U}}_3 \times_4 \overline{\mathbf{U}}_4$.

In Step 1, the contraction along mode-4 is performed by multiplying the reshaped version of the subvector $\overline{\mathbf{J}}_\beta \in \mathbb{C}^{I_3 \times I_4}$ with $\overline{\mathbf{U}}_{\mathbf{4}}$. The result is transposed to obtain a $r_4 \times I_3$ matrix and then contracted along mode-3 by its multiplication with $\overline{\mathbf{U}}_{\mathbf{3}}$. In Step 2, the resulting $r_4 \times r_3$ matrix is reshaped into a length $r_3 r_4$ vector and the core tensor $\boldsymbol{\mathcal{G}}_{\alpha\beta} \in \mathbb{C}^{r_1 \times r_2 \times r_3 \times r_4}$ is reshaped into a matrix $\overline{\mathbf{G}}_{\alpha\beta} \in \mathbb{C}^{(r_1 r_2) \times (r_3 r_4)}$. The MVM is performed to result in a vector of length $r_1 r_2$, which is reshaped into a matrix of $r_1 \times r_2$. In Step 3, contraction of $\overline{\mathbf{U}}_{\mathbf{2}}^\dagger$ and $\overline{\mathbf{U}}_{\mathbf{1}}^\dagger$ with the result of Step 2 are performed in the same manner as Step 1 with the only difference being that the transposed versions of these factor matrices should be used for proper contraction. The result of Step 3 is then reshaped into a vector $\mathbf{J}_\alpha \in \mathbb{C}^{I_1 I_2}$, representing $\mathbf{J}_\alpha = \overline{\mathbf{Z}}_{\alpha\beta} \mathbf{J}_\beta$.

### d. *FFT for Inadmissible Blocks*

The MVM of an inadmissible block $\overline{\mathbf{Z}}_{\alpha\beta} \in \mathbb{C}^{(b_x b_y \times b_x b_y)}$ with a subvector $\mathbf{J}_\beta \in \mathbb{C}^{b_x b_y}$ is accelerated by FFT. Note that there are only 9 inadmissible blocks associated with each source group $\beta$ of center $(x_\beta, y_\beta)$, including one self-interaction block (observation group with center $(x_\beta, y_\beta)$), four edge-adjacent interaction blocks (observation groups with center $(x_\beta, y_\beta \pm \Delta y b_y)$ or $(x_\beta \pm \Delta x b_x, y_\beta)$), and four corner-adjacent interaction blocks (observation groups with center $(x_\beta \pm \Delta x b_x, y_\beta \pm \Delta y b_y)$). Naively, one needs to store the circulant matrix for every inadmissible block. However, as $G_0(kR)$ is only a function of the distance $R$, $\Delta x = \Delta y$, and $b_x = b_y$, one needs to store only three circulant matrices and reuse them for all inadmissible blocks. More specifically, assuming the source group is centered at $(0,0)$, the three unique circulant matrices are those associated with observation group centered at $(0,0)$, $(0, \Delta y b_y)$ and $(\Delta x b_x, \Delta y b_y)$, respectively. Note that different padding sizes are required for these three circulant matrices. Specifically, the inadmissible block is embedded in a circulant matrix of sizes $2b_y \times 2b_x$, $4b_y \times 2b_x$ and $4b_y \times 4b_x$, respectively. The MVM with one inadmissible block thus consists of zero-padding and forward FFT of the input vector, elementwise multiplication with the precomputed circulant spectrum, inverse FFT and extraction of the output vector [40].

This strategy ensures that the MVM involving all inadmissible blocks can be evaluated in $\mathcal{O}(b_x b_y \log(b_x b_y))$ time with $\mathcal{O}(b_x b_y)$ memory overhead, making it well suited for large-scale problems and repeated iterations.

In addition to the above-described ID-Tucker-FFT scheme, we also consider a baseline scheme called ID-SVD-FFT used in [30], which is similar to ID-Tucker-FFT but replaces ID-Tucker of each admissible block with an ID-SVD-based matrix compression algorithm.

In what follows, we provide a complete analysis of the memory requirement, setup time and MVM time of ID-Tucker-FFT for high-frequency 2D VIE.

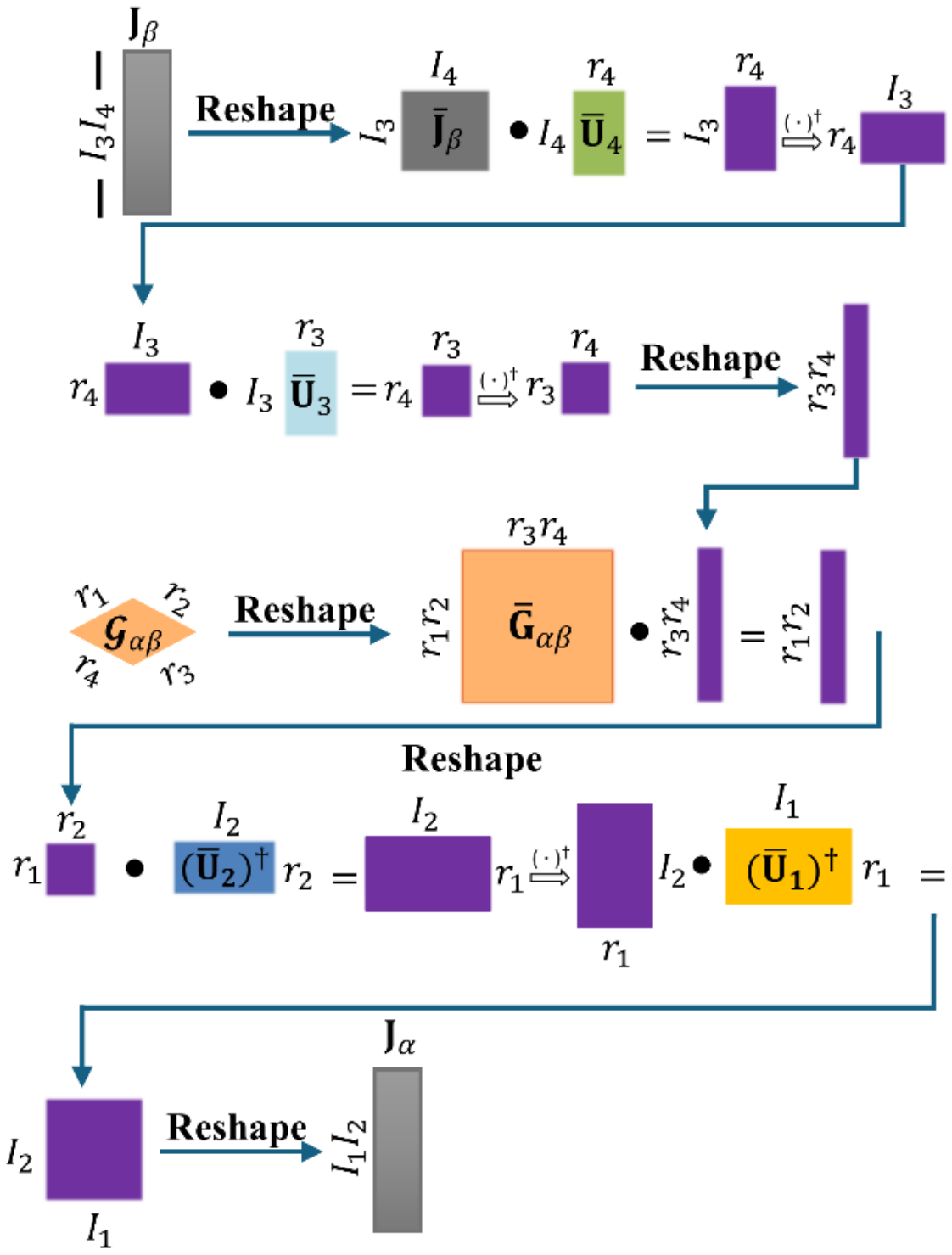

Fig.6. Contraction of tensor $\boldsymbol{\mathcal{Z}}_{\alpha\beta} \in \mathbb{C}^{I_1 \times I_2 \times I_3 \times I_4}$ with an arbitrary vector $\mathbf{J}_\beta \in \mathbb{C}^{I_3 I_4}$ resulting in $\mathbf{J}_\alpha \in \mathbb{C}^{I_1 I_2}$. † indicates transpose operator.

## *C. Complexity Analysis of ID-Tucker-FFT*

For simplicity of the analysis, we assume the computation domain is $[0,1]^2$, $N = N_t = \mathcal{O}(\omega^2)$ and $N_x = N_y = \sqrt{N}$ in this subsection. Let each group have $B = b_x b_y$ number of pixels with $b_x = b_y = \sqrt{B}$ . For each group, there are $\mathcal{O}(N/B)$ admissible pairs and $\mathcal{O}(1)$ inadmissible pairs. During the setup phase, we perform the ID-Tucker decomposition for each unique admissible pair and compute the circulant matrix and its FFT for each unique inadmissible pair; during each iteration, we perform MVM for all group pairs using either ID-Tucker or FFT. In the analysis below, we choose $B = N^\psi$. The choice $\psi = 0.5$ used in the analysis and in the numerical experiments is justified at the end of this subsection. The estimates derived below hold for a fully occupied square domain partitioned into square groups, and the memory requirement refers to the storage of the compressed operator, i.e., the factor matrices and core tensors of the unique admissible blocks and the circulant matrices of the unique inadmissible blocks. The $\mathcal{O}(N)$ storage of the solution vector is not included. Sparse and rectangular domains are discussed at the end of this subsection.

We first analyze the costs associated with ID-Tucker. Among the $\mathcal{O}(N/B)$ admissible pairs, there are $P = \mathcal{O}(q)$ observation groups with distance $d = qa$ away from the source group where $q \in \{1, \ldots, \sqrt{N/B}\}$ and $a = \mathcal{O}(\frac{\sqrt{B}}{\sqrt{N}})$ is the radius of each group. Let $r_m = \max(r_1, r_2, r_3, r_4)$, it is essential to understand the ranks of ID-Tucker in the high-frequency regime. Most importantly, $r_m = \mathcal{O}\left(\frac{\omega a^2}{d}\right) = \mathcal{O}\left(\frac{\sqrt{B}}{q}\right) = \mathcal{O}(\frac{N^{\psi/2}}{q})$ depends on $N$ (see Section 3.2.1 of [24]). During the setup phase, the computational cost of ID-Tucker of each unique pair is dominated by the QR factorizations in Step 4 of Algorithm 1, namely $\mathcal{O}(\sqrt{B}|\Gamma|^2)$ with $|\Gamma| = \mathcal{O}(r_m)$ proxies, and $\mathcal{O}(r_m^4)$ for the evaluation of the core tensor. The memory requirement for storing an ID is $\mathcal{O}(\sqrt{B}\, r_m + r_m^4)$ where the first and second terms represent the storage requirement for the factor matrices and core tensor, separately. Therefore, the setup time $S^{Tucker}$ and storage cost $Q^{Tucker}$ of ID-Tucker for all unique pairs are:

$$S^{Tucker} = \sum_{q=1}^{\sqrt{N/B}} \mathcal{O}(\sqrt{B}\, r_m^2 + r_m^4)\, P$$

$$= \mathcal{O}(N^{1-\psi}) + \mathcal{O}(N^{1-\psi/2}) + \mathcal{O}(N^{1.5\psi} \log N) + \mathcal{O}(N^{2\psi}) \quad (7)$$

$$Q^{Tucker} = \sum_{q=1}^{\sqrt{N/B}} \mathcal{O}(\sqrt{B}\, r_m + r_m^4)\, P$$

$$= \mathcal{O}(N^{1-\psi}) + \mathcal{O}(N^{1-\psi/2}) + \mathcal{O}(N^{(1+\psi)/2}) + \mathcal{O}(N^{2\psi}) \quad (8)$$

The terms in (7) and (8) follow from $r_m \simeq c_\epsilon + \kappa\sqrt{B}/q$ and $P = \mathcal{O}(q)$ . The floor $c_\epsilon$ gives $\mathcal{O}(N^{1-\psi})$ for the cores and $\mathcal{O}(N^{1-\psi/2})$ for the factor matrices of the $\mathcal{O}(N/B)$ unique offsets. The tail $\kappa\sqrt{B}/q$ gives $\mathcal{O}(N^{1.5\psi} \log N)$ for the QR factorizations and $\mathcal{O}(N^{(1+\psi)/2})$ for the factor matrices. The cores of the few nearest offsets, whose ranks are $\mathcal{O}(\sqrt{B})$, give $\mathcal{O}(N^{2\psi})$.

During each iteration, the computational cost of one TVM associated with one admissible block of sizes $\mathbb{C}^{\sqrt{B} \times \sqrt{B} \times \sqrt{B} \times \sqrt{B}}$ is detailed in Table 1, which summarizes the cost of

$$\mathcal{O}(B r_m + \sqrt{B} r_m^2 + r_m^4) \quad (9)$$

The total TVM cost for all admissible pairs, $M^{Tucker}$, can be thus estimated as

$$M^{Tucker} = \frac{N}{B} \sum_{q=1}^{\sqrt{N/B}} \mathcal{O}(B r_m + \sqrt{B} r_m^2 + r_m^4) P$$

$$= \mathcal{O}(N^{2-\psi}) + \mathcal{O}(N^{1.5}) + \mathcal{O}(N^{1+\psi}) \quad (10)$$

Next, we analyze the costs associated with FFT for the inadmissible blocks. During the setup phase, only $\mathcal{O}(1)$ unique circulant matrices and their FFTs need to be computed, leading to setup time $S^{FFT}$ and storage cost $Q^{FFT}$ as

$$S^{FFT} = \mathcal{O}(B \log B) = \mathcal{O}(N^\psi \log N) \quad (11)$$

$$Q^{FFT} = \mathcal{O}(B) = \mathcal{O}(N^{\psi}) \tag{12}$$

During each iteration, the total MVM cost for all inadmissible pairs, $M^{FFT}$, can be estimated as

$$M^{FFT} = \left(\frac{N}{B}\right)\mathcal{O}(B \log B) = \mathcal{O}(N \log N) \tag{13}$$

As can be seen from above, $S^{Tucker}$, $Q^{Tucker}$ and $M^{Tucker}$ dominate over $S^{FFT}$, $Q^{FFT}$ and $M^{FFT}$, respectively. The MVM time in (10) is minimized by $\psi = 0.5$, i.e., $B = \sqrt{N}$, which gives $\mathcal{O}(N^{1.5})$. For this choice, the setup time and the memory requirement are both $\mathcal{O}(N)$ asymptotically. The $\mathcal{O}(N)$ terms, however, stem only from the few nearest offsets and carry small constants. In practical regimes, the setup time and the memory are therefore dominated by the $\mathcal{O}(N^{0.5})$ and $\mathcal{O}(N^{0.75})$ terms, respectively (Section III.C). If, instead, the setup time and the memory were minimized, $\psi = 0.4$ would give $\mathcal{O}(N^{0.8})$ for both, at the price of an MVM time of $\mathcal{O}(N^{1.6})$. Since the MVM is repeated in every iteration, we follow in this manuscript the choice $B = \sqrt{N}$ that minimizes the MVM time.

Following a similar analysis with $B = \sqrt{N}$, the total setup time, memory requirement and MVM time per iteration of the baseline ID-SVD-FFT scheme are $\mathcal{O}(N)$, $\mathcal{O}(N)$ and $\mathcal{O}(N^{1.5})$, respectively, since it stores dense factors of length $B$ for each unique offset.

For a sparse structure ($N < N_t$), the costs are not functions of $N$ alone. Let $N_u$ denote the number of distinct offsets among all admissible pairs of the $G$ non-empty groups. Owing to the translational invariance of Green's function, only one ID-Tucker representation is computed and stored for each distinct offset. Therefore, $S^{Tucker}$ and $Q^{Tucker}$ are the sums of the per-offset costs in (7) and (8) over these $N_u$ offsets, with $N_u \leq \min(G^2, \mathcal{O}(N_t/B))$; they depend on the spatial distribution of the non-empty groups and, for a given bounding box, cannot exceed those of the fully occupied box, while $S^{FFT}$ and $Q^{FFT}$ remain unchanged. Similarly, $M^{Tucker}$ is the sum of (9) over the admissible pairs of non-empty groups, whose number is at most $G^2$, and $M^{FFT} = \mathcal{O}(GB\mathrm{log}B)$; i.e., the MVM cost depends only on the non-empty groups. For rectangular domains and groups whose aspect ratios are fixed as the problem size grows, the same argument applies, and the aspect ratios change only the constants, not the exponents.

TABLE I
TVM COMPLEXITY ANALYSIS WITH ID-TUCKER

| Step | Complexity |
| --- | --- |
| Contraction in Mode-4 | $\mathcal{O}(Br_4)$ |
| Contraction in Mode-3 | $\mathcal{O}(\sqrt{B}r_3r_4)$ |
| Contraction in Core Tensor | $\mathcal{O}(r_1r_2r_3r_4)$ |
| Contraction in Mode-2 | $\mathcal{O}(\sqrt{B}r_1r_2)$ |
| Contraction in Mode-1 | $\mathcal{O}(Br_1)$ |
| Total | $\mathcal{O}(B(r_4 + r_1) + \sqrt{B}(r_1r_2 + r_3r_4) + r_1r_2r_3r_4)$ |

## III. NUMERICAL RESULTS

This section presents numerical examples of the proposed ID–Tucker–FFT accelerated VIE solver for two-dimensional high-frequency $\mathrm{TM_z}$ scattering problems. The objective of these experiments is to assess the solver's efficiency, accuracy, scalability, and real-life applicability across a broad range of electromagnetic problems. All simulations were executed on a Linux workstation (Intel Xeon Gold 6238R CPU and 754 GB of RAM). The code is written in C++ and compiled with GCC 11.4 (C++17). FFT operations use the FFTW3 library, and dense linear-algebra kernels use the Eigen library. In all examples, we use a single CPU core (i.e., no parallelization) to assess the algorithmic acceleration achieved by the proposed technique relative to other techniques. Unless stated otherwise, the tolerance used for all matrix/tensor decompositions and the convergence threshold for the iterative solver (generalized minimal residual method (GMRES)) were set to $10^{-3}$. The memory reported in the figures and tables of this section is the storage of the compressed operator. That includes the factor matrices, core tensors and the FFT'ed circulant matrices for inadmissible blocks for ID-Tucker-FFT; truncated low-rank matrices and the same FFT'ed circulant matrices for ID-SVD-FFT; and the FFT'ed circulant matrix defined on the bounding box of the structure for the FFT scheme. It excludes the solution vector, which requires $\mathcal{O}(N)$ storage and is common to all three schemes, as well as the temporary arrays of the setup stage.

In the following subsections, we show the compression performance of a single admissible block (Section III.A), the accuracy and complexity validation on canonical geometries (Section III.B and C), and real-life applicability to photonic crystals (Section III.D), optical lens (Section III.E), and RF channel characterization (Section III.F).

### *A. Single Block Compression*

This subsection demonstrates the compression ratio and setup time for a single admissible block representing interaction between two groups horizontally separated by a distance $d$, comparing ID-Tucker with HOSVD–Tucker [25] and ID–SVD. Here we set $\lambda = 1$ m and use spatial resolution $\lambda/10$. The compression ratio and setup time with varying $B$ ($B = 100$ or 10000) and $d$ are plotted in Fig. 7 and Fig. 8, respectively.

Note that ID-Tucker is a faster version of HOSVD–Tucker with the same compression ratio, and we only show the results of ID-Tucker in Fig. 7. As shown in Fig. 7, ID–Tucker achieves compression ratios up to ~68× higher than ID–SVD. It is important to note that HOSVD–Tucker requires the formation of the full tensor of size $\sqrt{B} \times \sqrt{B} \times \sqrt{B} \times \sqrt{B}$, which quickly becomes intractable for larger problems.

It is clear from Fig. 8 that ID-Tucker exhibits up to 21,900× speed-up compared to HOSVD-Tucker, and 2.4× speed-up compared to ID-SVD. Note that both ID-Tucker and ID-SVD use proxy indices to speed up the decomposition and exhibit similar ranks. That said, ID-Tucker works on unfolding matrices $(\mathcal{O}(r_m) \times \mathcal{O}(\sqrt{B}))$ much smaller than ID-SVD $(\mathcal{O}(r_m) \times \mathcal{O}(B))$, leading to faster compression particularly for larger $B$ (see the speedup differences with $B = 100$ in Fig. 8(a) and 10000 in Fig. 8(b)). To summarize, this subsection justifies the memory and computational efficiency of ID-Tucker for compressing a single admissible block.

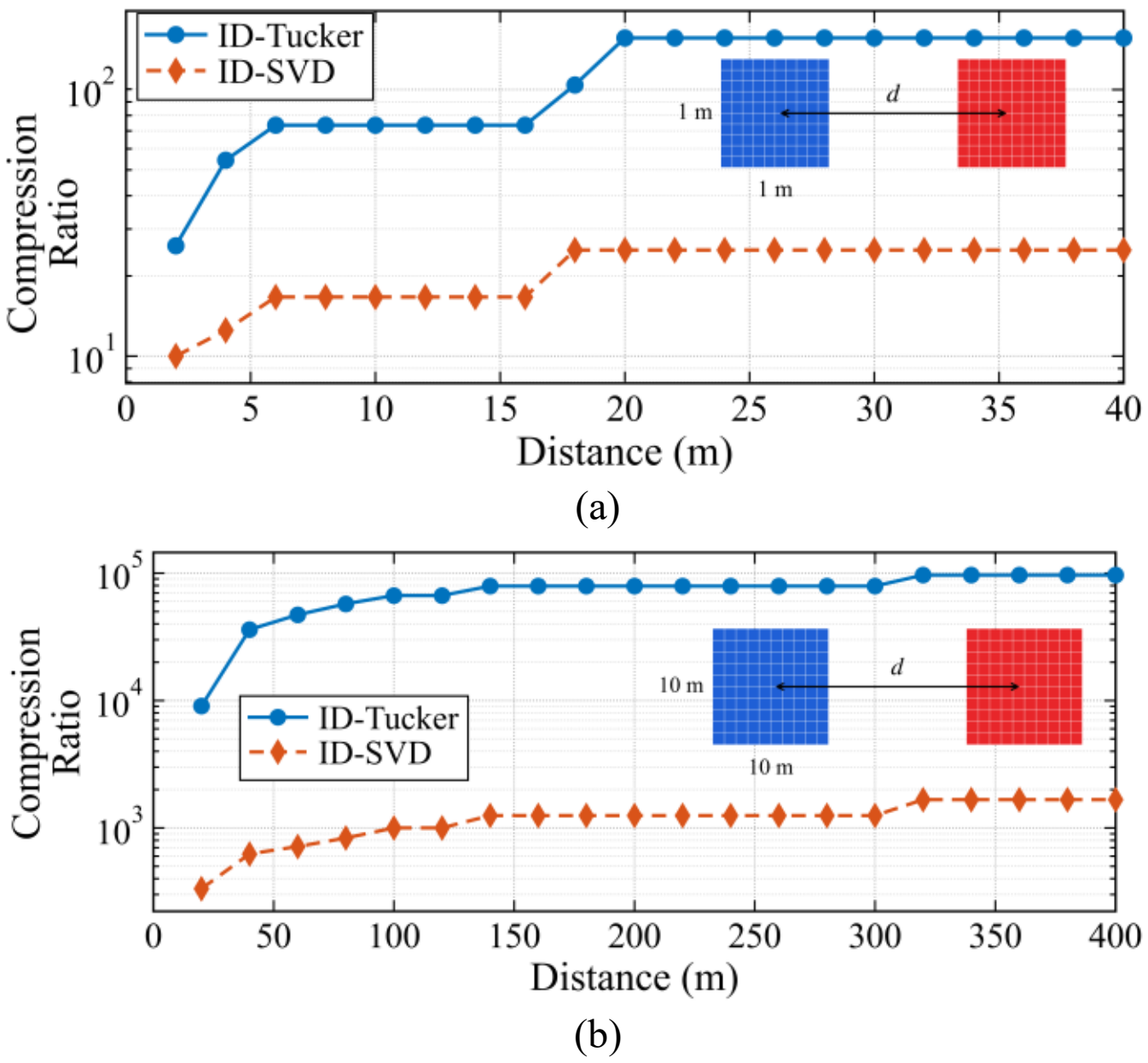

Fig. 7. Compression ratios for ID-Tucker and ID-SVD methods with block sizes (a) 1 meter ($\lambda$) (b) 10 meters ($10\lambda$).

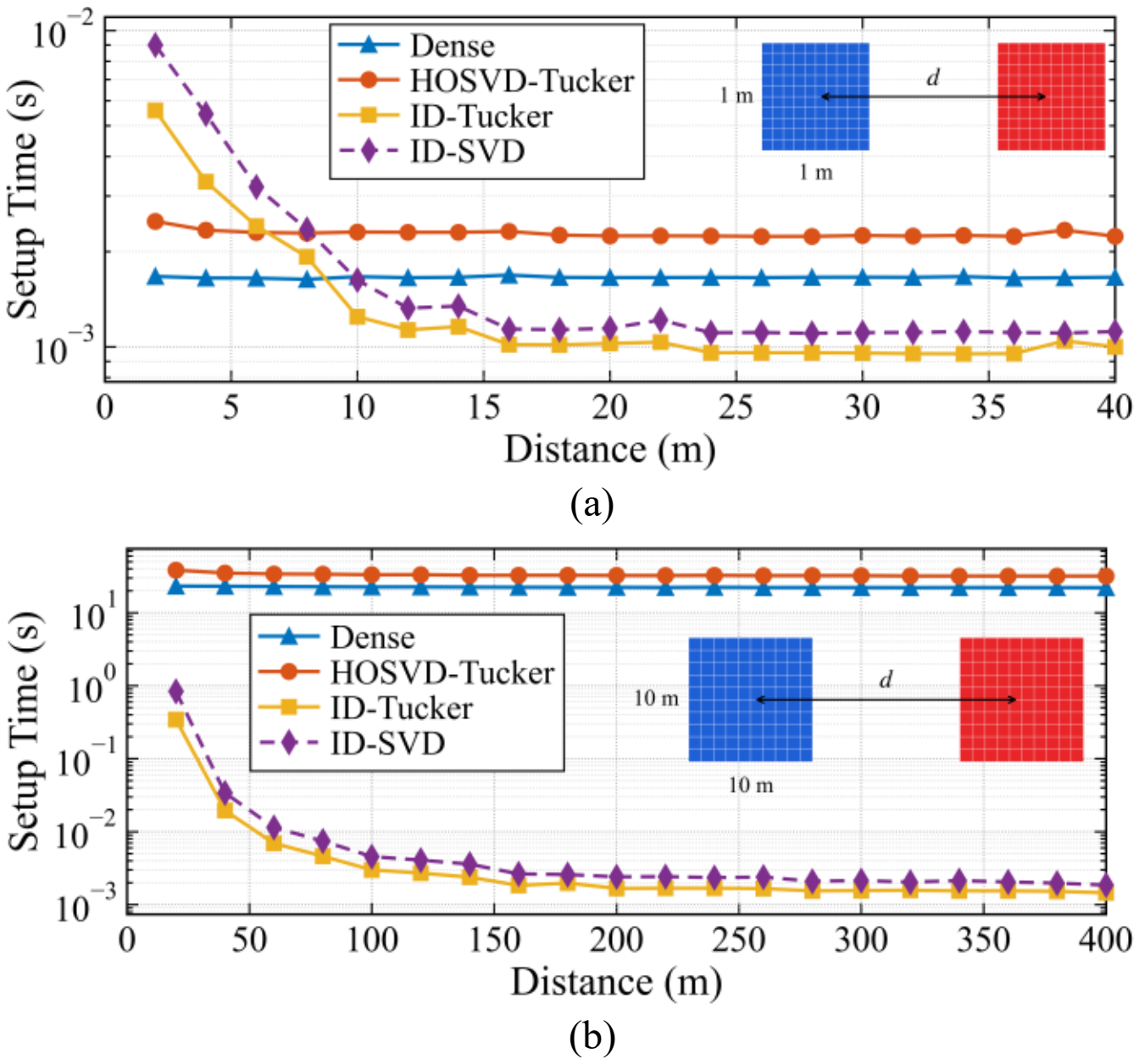

Fig. 8. Setup times for different methods with block sizes (a) 1 meter ($\lambda$) (b) 10 meters ($10\lambda$).

## *B. Mie Validation*

To demonstrate the accuracy of the proposed ID–Tucker–FFT-accelerated VIE solver, we analyze scattering from an infinite circular dielectric cylinder and compare its accuracy against the Mie series solution as the reference. The test case consists of a dielectric cylinder with radius $a = \lambda$, relative permittivity $\epsilon_r = 2$ residing in free space and illuminated by a $\mathrm{TM_z}$-polarized plane wave at frequency $f = 10$ GHz. The computational domain is discretized into 3750 pixels in each dimension, resulting in around $N_t = 14$ million pixels in total (pixel size $\lambda/1500$). This dense mesh is used to accurately resolve wave propagation and scattering effects as well as geometrical details. A coarser grid with 250 pixels in each dimension ($\lambda/100$) is also considered. The geometry and discretized model of the circular cylinder are shown in Fig. 9.

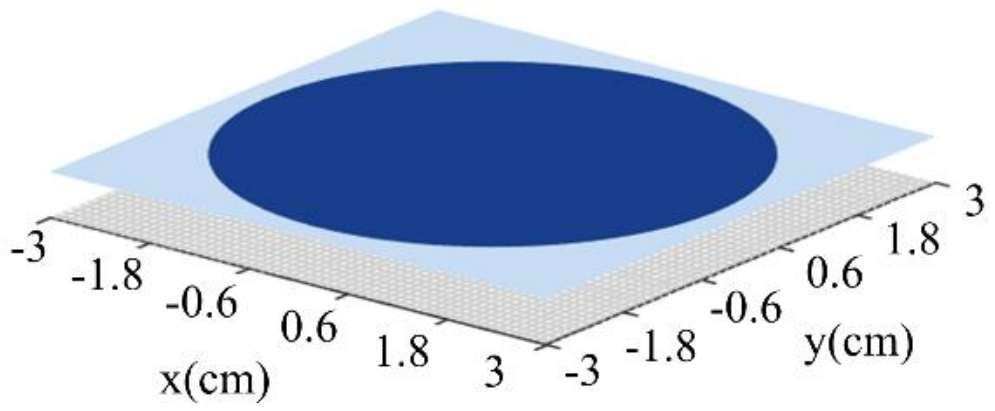

Fig. 9. Geometry for Mie validation: circular dielectric cylinder ($a = \lambda, \epsilon_r = 2$) in free space illuminated by $TM_z$-polarized plane wave at a frequency of $f = 10$ GHz.

Although the Mie-series solution provides the exact analytical reference for this geometry, it is important to note that the discretized VIE inherently introduces staircasing errors due to the square pixelization of the circular boundary. That said, the proposed solver accurately calculates the total fields. The numerically computed total E-field exhibits excellent agreement with the Mie series result, with the magnitude error remaining below $3 \times 10^{-3}$ and $10^{-4}$ across the entire observation domain for the pixel sizes of $\lambda/100$ and $\lambda/1500$, respectively, as illustrated in Fig. 10.

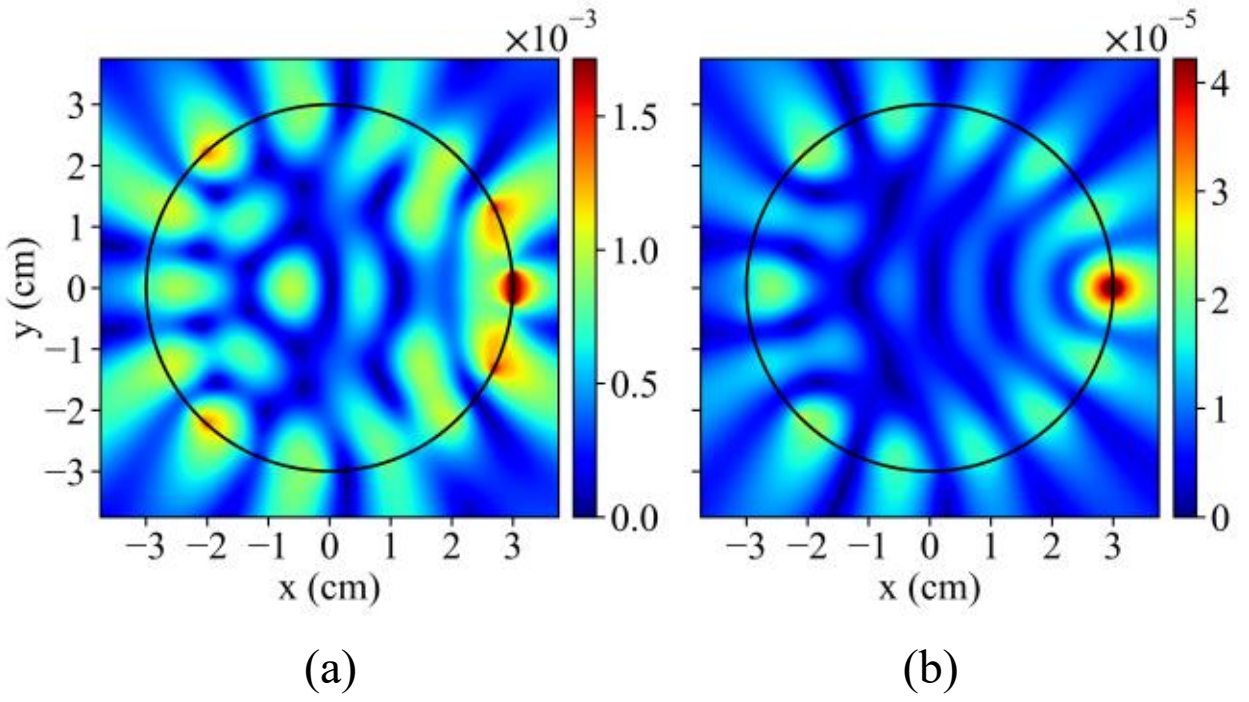

Fig. 10. Absolute value of the error in total field compared to Mie scattering, normalized by the maximum value of the total field*, for pixel sizes of (a)* $\lambda/100$ *and (b)* $\lambda/1500$.

The error is defined as the magnitude of the difference between the total fields computed by the Mie series and those obtained with the ID-Tucker-FFT-accelerated VIE solver. It decreases by more than an order of magnitude when the pixel size is reduced from $\lambda/100$ to $\lambda/1500$. The error distribution is smooth and spatially correlated with the discretized cylinder boundary, further confirming that the dominant error source is geometric pixelization rather than compression-induced approximation.

## *C. Complexity Validation*

A canonical square dielectric plate of $\epsilon_r = 20$ discretized with $N = 900^2$ to $2{,}560{,}000^2$ pixels and $\lambda/10$ spatial resolution is used to validate the computational complexity of ID-Tucker-FFT and compare it with that of ID-SVD-FFT and FFT schemes, where $\lambda$ represents the free-space wavelength. In all the following discussions, this convention is adopted. Fig.11 shows the total setup time required by the ID–SVD-FFT and ID–Tucker-FFT accelerated solvers. ID–Tucker-FFT consistently requires less setup time and achieves up to a 2.9× reduction compared to ID–SVD-FFT, and up to 24× compared to FFT. This behavior aligns with the complexity analysis in Section II.C, which assumes $N = N_t$. Fig. 11(b) marks the regimes of the measured setup time by its local slope. Up to $N \approx 3 \times 10^{10}$, the setup time follows $\mathcal{O}(N^{0.5})$, i.e., the fixed work per unique offset, because the number of unique offsets grows as $\sqrt{N}$. From $N \approx 3 \times 10^{10}$ up to the largest measured size it follows that of $\mathcal{O}(N^{0.75}\log N)$, the QR factorizations of the factor matrices. The asymptotic $\mathcal{O}(N)$ term of the cores of the few nearest offsets, whose ranks grow as $\mathcal{O}(\sqrt{B})$, is expected to take over only beyond $N \approx 3 \times 10^{13}$.

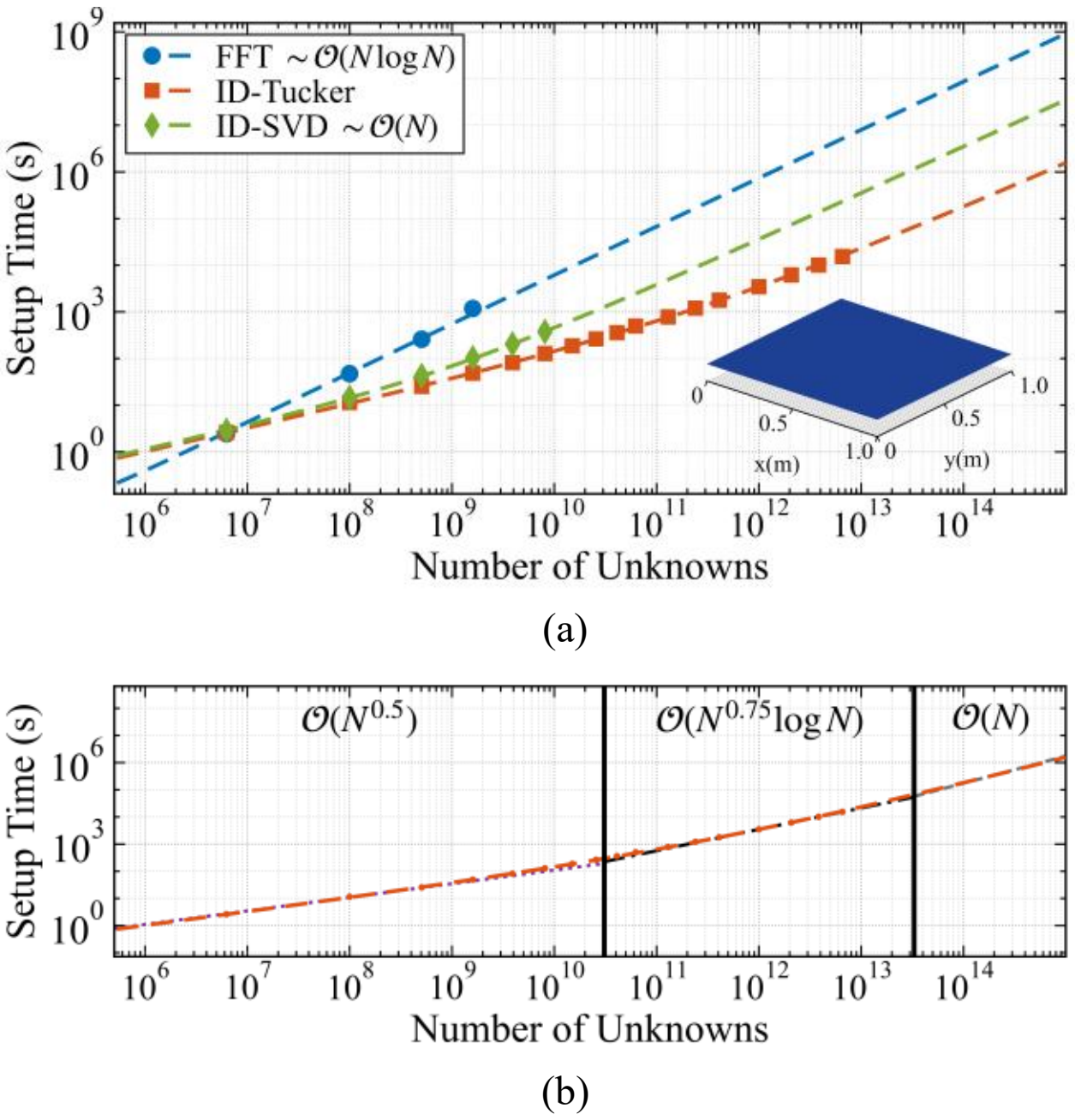

Fig. 11. (a) Setup time for dielectric plates with increasing sizes. (b) Regimes of the ID-Tucker setup time.

Fig. 12 compares the memory consumption of the ID-Tucker-FFT, ID-SVD-FFT, and FFT-accelerated solvers. The proposed ID–Tucker–FFT approach requires up to 220× and 325× less memory than FFT and ID-SVD-FFT, respectively. This is largely attributed to its $\mathcal{O}(N^{0.75})$ memory requirement analyzed in Section II.C. Although (8) is asymptotically $\mathcal{O}(N)$, the cores of the few nearest offsets do not dominate the $\mathcal{O}(N^{0.75})$ term of the factor matrices and it is expected to overtake around $N \approx 7 \times 10^{21}$. Over the whole measured range, the memory therefore follows $\mathcal{O}(N^{0.75})$, and the asymptotic $\mathcal{O}(N)$ regime is not reached in practice.

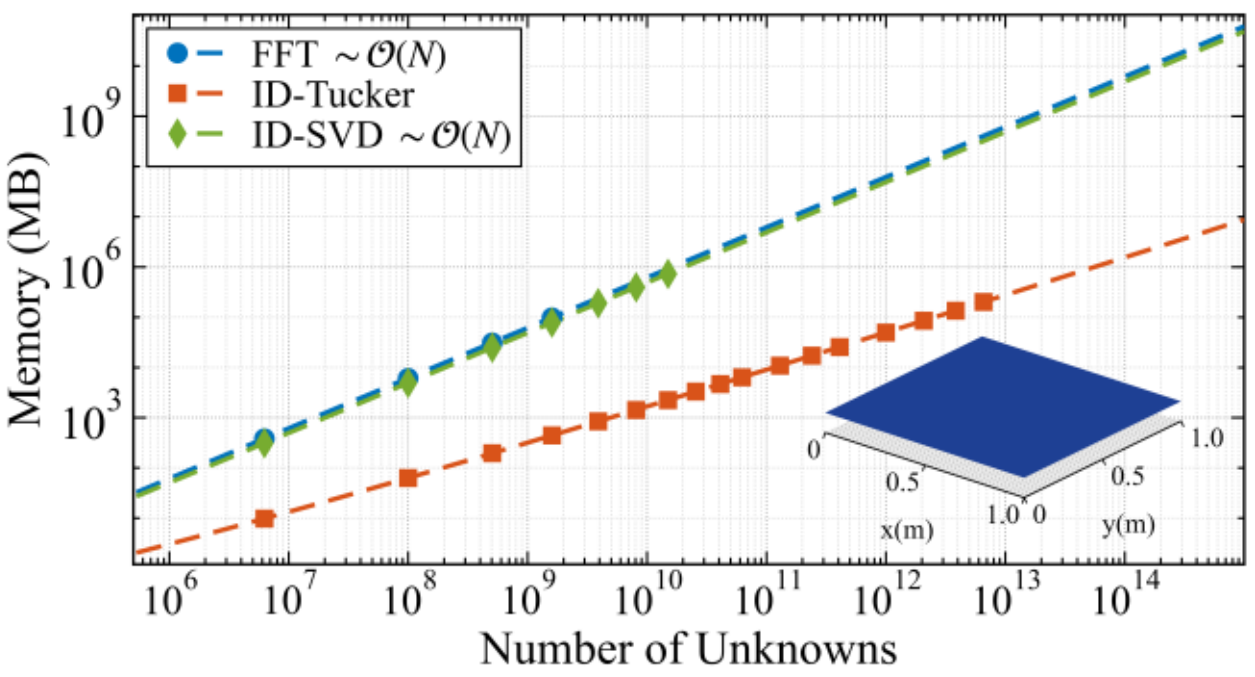

Fig. 12. Memory requirements for dielectric plates with increasing sizes.

Fig. 13 shows the MVM time of the three schemes, where the admissible blocks of ID-Tucker-FFT are multiplied by TVMs. As expected, FFT provides the fastest per-iteration time because of its $\mathcal{O}(N \log N)$ complexity and the fact that no empty cells exist for this test case. The ID–Tucker–FFT and ID–SVD–FFT approaches exhibit a similar $\mathcal{O}(N^{1.5})$ behavior due to similar tensor and matrix ranks for 2D high-frequency VIE. Fig. 13(b) shows that the ID–Tucker–FFT MVM time follows the $\mathcal{O}(N^{1.5})$ of (10) from $N \approx 10^6$ on. ID–Tucker–FFT is nevertheless up to 2.6× faster per MVM than ID–SVD–FFT. That said, we foresee that for irregular structures that lead to empty cells, ID-Tucker-FFT becomes more advantageous than FFT in terms of MVM time (see Sections III.D-III.F).

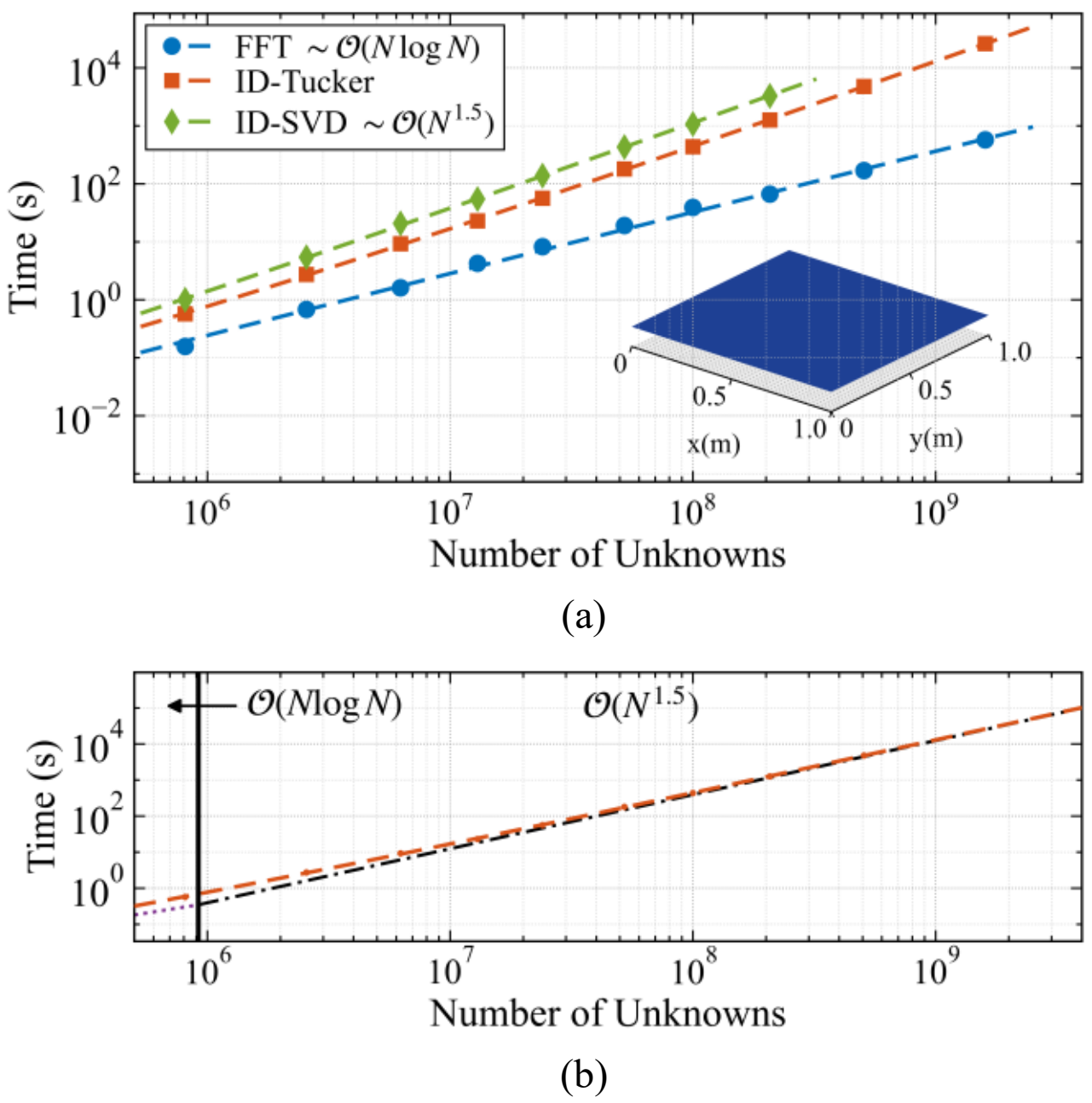

Fig. 13. (a) Multiplication time requirements for dielectric plates with increasing sizes. (b) Regimes of the ID-Tucker-FFT multiplication.

The largest problem sizes in Figs. 11 and 12 are limited by the 754 GB memory of the workstation, and they differ by orders of magnitude between the three schemes. Due to the high memory requirements of FFT method, it could not be run beyond $N = 1.6 \times 10^9$, where its operator already occupies $9.8 \times 10^4$ MB. ID–SVD–FFT stores low-rank factors of length $B$ for each unique admissible pair, so that its memory grows as $\mathcal{O}(N)$, and its operator reaches $7.3 \times 10^5$ MB at $N = 1.5 \times 10^{10}$, the largest size that fits into the memory. ID–Tucker–FFT, in contrast, stores for each of the $\mathcal{O}(\sqrt{N})$ unique admissible pairs only factor matrices of length $\sqrt{B}$ and a small core tensor, and building its operator requires no array of length $N$. Its setup time and memory were therefore measured up to $N = 6.6 \times 10^{12}$ unknowns, i.e., more than 400 times beyond ID–SVD–FFT and 4000 times beyond FFT. At this size, the compressed operator occupies $2.0 \times 10^5$ MB and is built in 4.3 hours on a single core, whereas the FFT of the circulant matrix alone would require $4.0 \times 10^8$ MB. Since a single vector of $6.6 \times 10^{12}$ unknowns already require $1.0 \times 10^8$ MB, the MVM times in Fig. 13 are reported up to $N = 1.6 \times 10^9$ for FFT and ID–Tucker–FFT and up to $N = 2.07 \times 10^8$ for ID–SVD–FFT.

Overall, ID–Tucker-FFT offers substantial advantages in memory saving and speedups in setup time compared to ID-

SVD-FFT and FFT, while also reducing the multiplication time by up to 2.6× compared to ID–SVD–FFT.

### *D. 90 Degree Bending Optical Waveguide*

The 90° bending waveguide is a practical test case with sparse geometry that supports strong multiple scattering and guided-wave behavior. The square-shaped photonic rods are chosen with length $\lambda/10$, and relative permittivity $\epsilon_r = 11.56$, and are placed on a square lattice with a period of four times the rod length. The discretization is set to be approximately $\lambda/50$ to resolve geometrical details. A line source placed at the entrance of the waveguide is used for excitation. The incident field due to the line source (plotted in [Fig.14(a)]) is given by

$$E^{inc}(x, y) = H_0^{(2)}\left(k\sqrt{(x - x_0)^2 + (y - y_0)^2}\right), \tag{14}$$

where $(x_0, y_0)$ is the location of the line source.

Fig.14(b) illustrates the computed total E-field (in logarithmic scale), and the field remains well confined in the waveguide, and Fig. 14(c) shows a close-up of the corner. Physically, the operating frequency lies inside the bandgap of the periodic rod lattice for the $\mathrm{TM}_z$ polarization, so that the field cannot propagate in the bulk of the crystal and decays exponentially away from the line defect, which therefore acts as a waveguide. Since no propagating state is available in the surrounding crystal, the guided wave follows the sharp 90° corner with little radiation loss, whereas a conventional dielectric waveguide would radiate strongly at such a bend [41]. The weak field observed outside the defect is due to the direct radiation of the line source and to the scattering at the waveguide entrance and corner. The waveguide is excited at $f = 193.5$ THz, on a $5000 \times 5000$ domain, corresponding to $2.5 \times 10^7$ pixels.

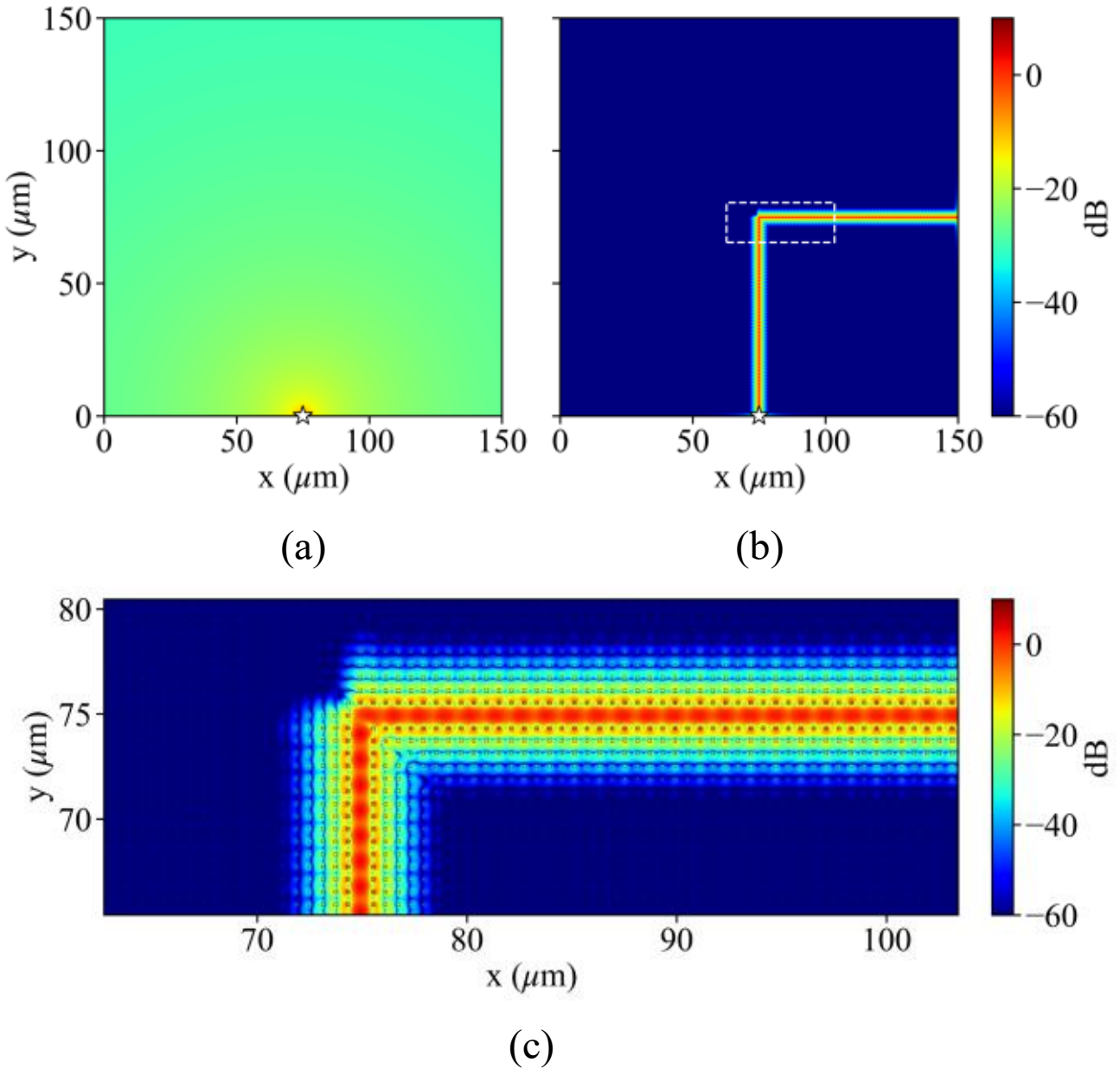

Fig. 14. Computed fields for the photonic-crystal waveguide (a)$|E_{inc}|$, incident field, generated from a line source (b)$|E_{tot}|$, the logarithmic scale magnitude of the total E-field distribution across the optical waveguide, (c) close-up of the dashed region in (b).

The corresponding MVM time and memory requirements for varying problem sizes (while keeping $\lambda/50$ spatial discretization) are shown in Fig. 15 and Fig. 16, respectively. For this geometry, the ID–Tucker–FFT-accelerated solver significantly outperforms the conventional FFT-based solver on both metrics. The proposed method achieves up to 12× reduction in MVM time and 771× reduction in memory requirement compared to the FFT scheme. The observed performance gain in MVM time is largely attributed to the sparse spatial distribution of the photonic crystal device's dielectric material. While the FFT solver processes the entire computational grid uniformly and incurs a computational cost proportional to the total number of pixels, the ID–Tucker–FFT solver selectively compresses only the well-separated interactions between non-empty groups. That said, the asymptotic complexity $\mathcal{O}(N^{1.5})$of MVM for ID–Tucker–FFT, is still less favorable than $\mathcal{O}(N \log N)$ of FFT, and complexity reduction by possibly multilevel extension of the proposed ID-Tucker-FFT scheme is ongoing work. Fig. 15(b) shows that the ID–Tucker–FFT MVM time of this sparse geometry follows the $\mathcal{O}(N^{1.5})$ of (10) from $N \approx 10^6$ on.

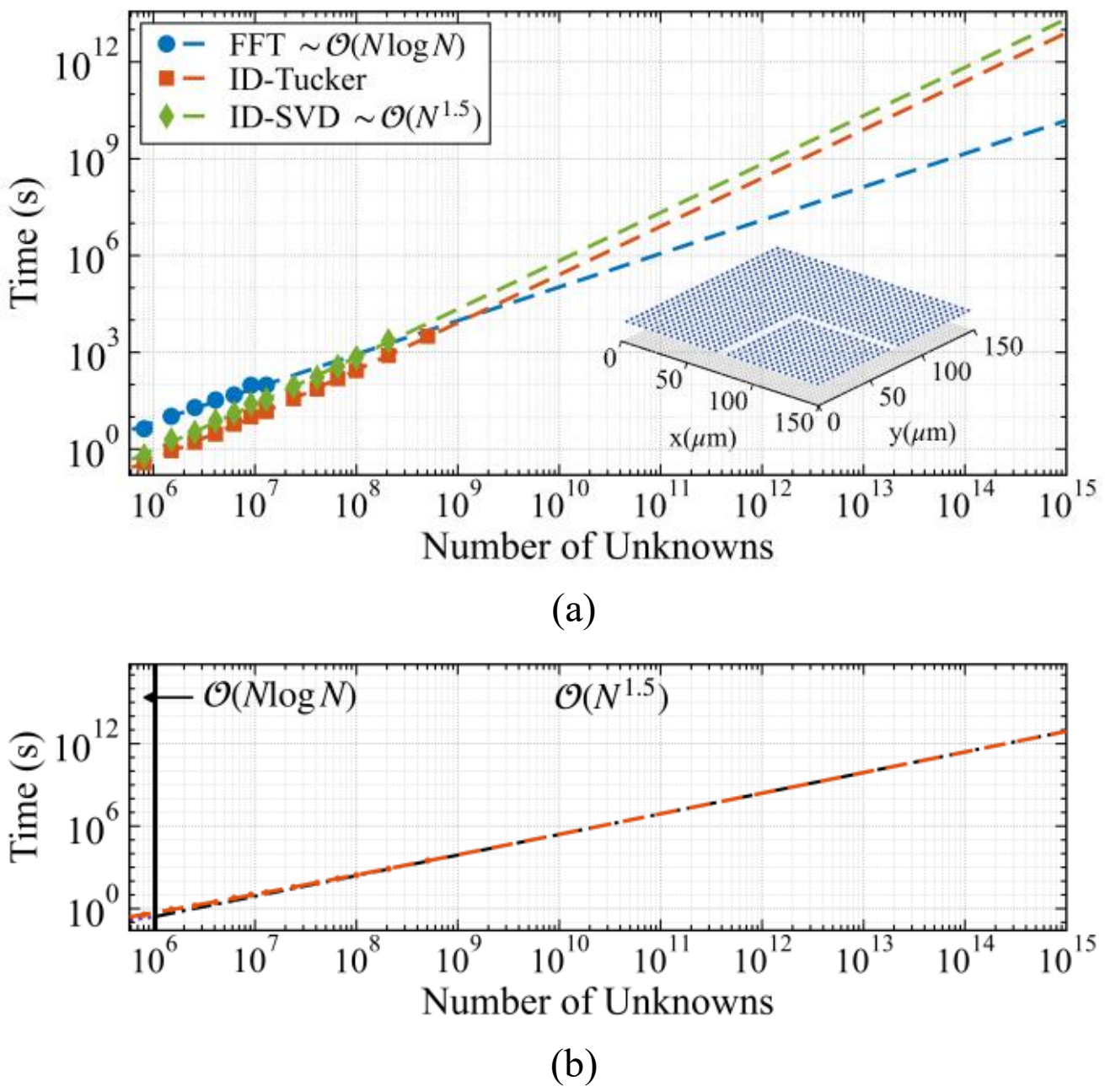

Fig. 15. Multiplication time requirements for optical waveguide structures with increasing sizes. (a) ID-Tucker-FFT and ID-SVD-FFT follow $\mathcal{O}(N^{1.5})$, while FFT follows $\mathcal{O}(N \log N)$. (b) Scaling regions of the ID-Tucker-FFT MVM time.

In comparison with ID–SVD–FFT, ID–Tucker–FFT provides a pronounced memory advantage, requiring up to 106× less memory for the same waveguide problem. This improvement stems from the higher-order nature of the Tucker decomposition, which captures correlations across multiple spatial dimensions simultaneously and avoids redundant storage of independent low-rank matrix factors. Although both schemes exhibit similar MVM scaling, ID-Tucker-FFT leads to a faster overall solution time, with up to 2.8× shorter MVM time.

Overall, these results demonstrate that even for moderately sparse but strongly interacting structures such as the optical bending waveguide, the proposed ID–Tucker–FFT solver offers an effective balance between numerical accuracy, computational efficiency, and memory scalability, and as a result is well suited for large-scale simulations of guided-wave and photonic devices on structured grids.

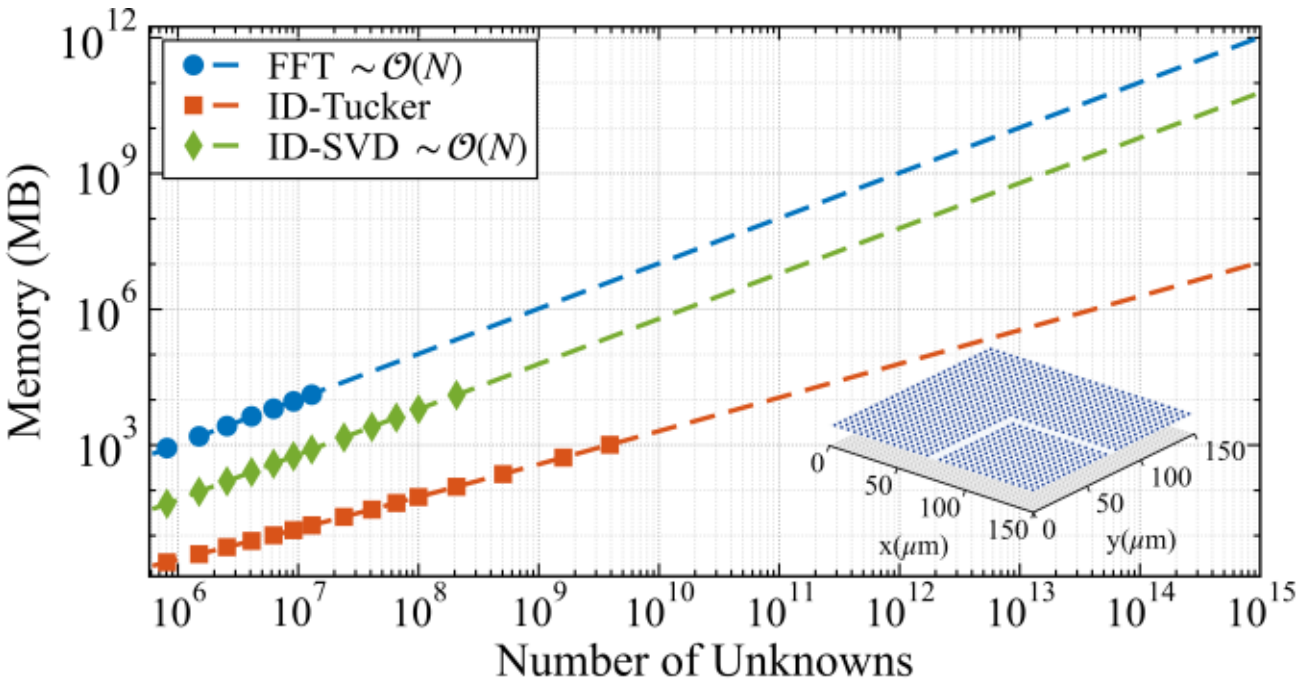

Fig. 16. Memory requirements for optical waveguide structures with increasing sizes. ID-Tucker-FFT follows $\mathcal{O}(N^{0.75})$, while ID-SVD-FFT and FFT follow $\mathcal{O}(N)$.

## *E. Optical Lens*

### *a. Uniform Discretization*

As another optical example, a single lens and a two-lens optical system are simulated using all three methods: ID-Tucker-FFT, ID-SVD-FFT, and FFT-accelerated solvers. Fig. 17 illustrates the computed E-fields, obtained with a pixel size of $\lambda/20$ on a $5000 \times 5000$ pixel domain for the single lens and on a $10000 \times 10000$ pixel domain for the two-lens system.

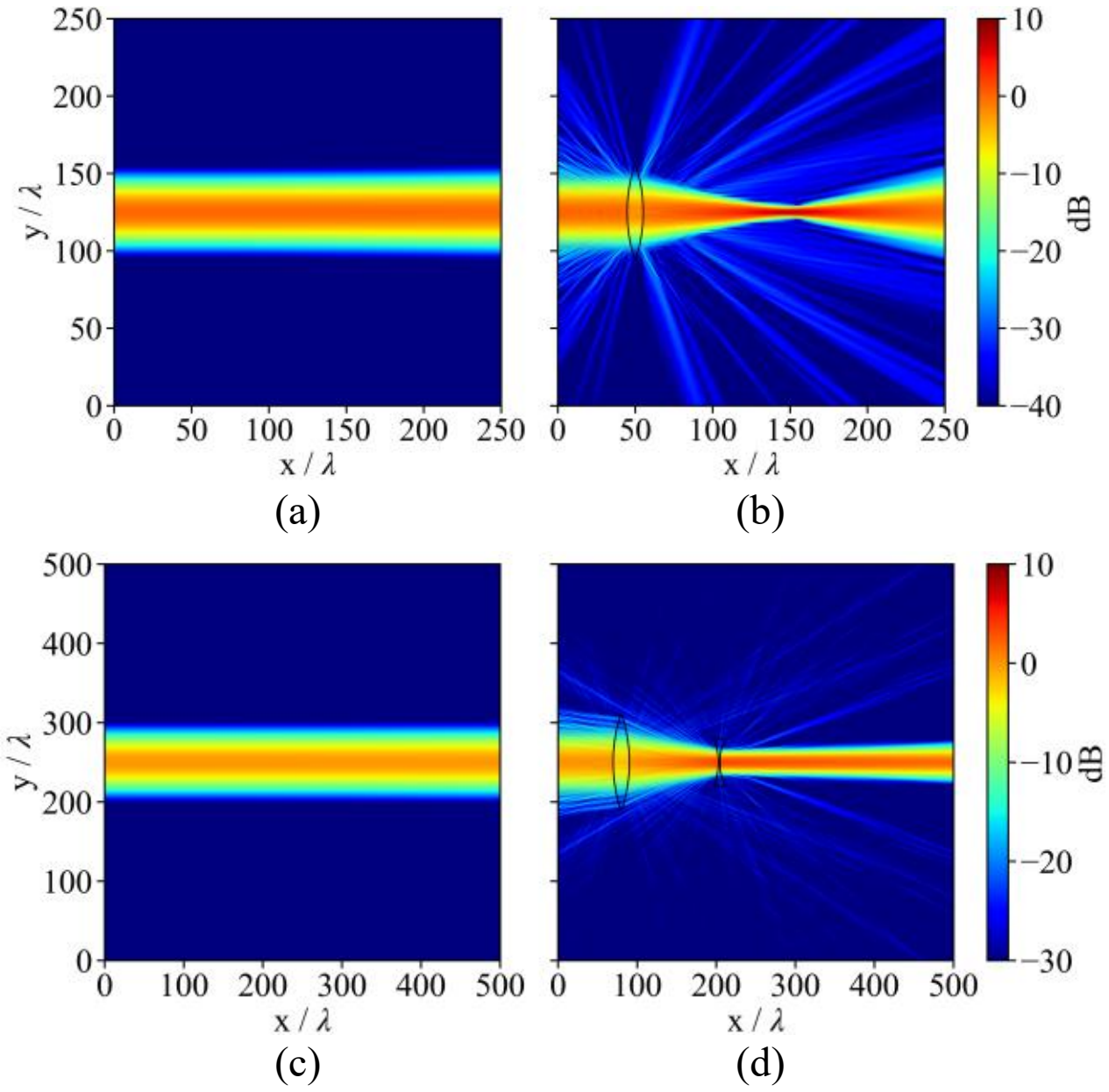

Fig. 17. Computed fields for the optical lens configuration (a)$|E_{inc}|$, logarithmic scale magnitude of the incident field, generated from a Gaussian source (b)$|E_{tot}|$, the logarithmic scale magnitude of the total E-field distribution across the geometry, for a single lens; (c), (d) the same quantities for the two-lens system.

Fig. 17(a) shows the logarithmic-scale magnitude of the incident field $|E_{inc}|$, generated by a Gaussian source placed at the left boundary. The beam propagates horizontally across the domain and exhibits a well-collimated profile as it enters the lens system. Fig. 17(b) shows the logarithmic-scale magnitude of the total E-field $|E_{tot}|$ for a single biconvex lens, which turns the collimated beam into a converging one that reaches a focal point behind the lens and diverges afterwards. Fig. 17(c) and (d) show the same quantities for the two-lens system. The focusing effect of the two dielectric lenses is clearly visible: the biconvex first lens focuses the beam, and the biconcave second lens, placed in front of the focal point, re-collimates it, so that a narrower collimated beam leaves the system (a Galilean beam reducer). Characteristic interference fringes and intensity variations are visible in the vicinity of each lens, arising from the superposition of refracted and scattered fields. These field distributions confirm that the full-wave solution by ID–Tucker–FFT solver accurately captures complex optical wave phenomena, including refraction, focusing, and multi-element scattering, thereby validating its applicability to realistic photonic simulation scenarios.

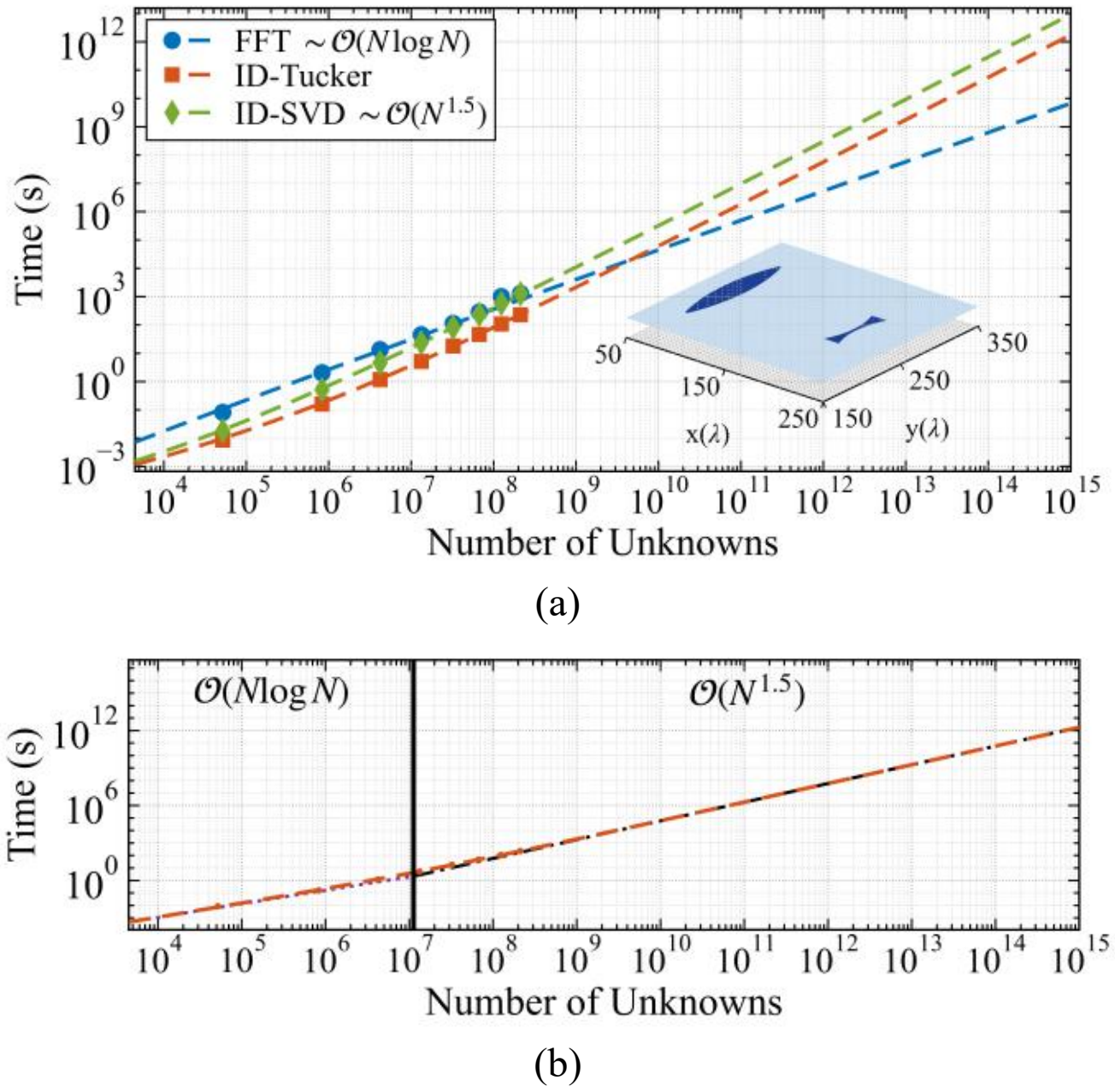

Fig. 18. Multiplication time requirements for optical lens configurations with increasing sizes. (a) ID-Tucker-FFT and ID-SVD-FFT follow $\mathcal{O}(N^{1.5})$, while FFT follows $\mathcal{O}(N \log N)$. (b) Terms of the ID-Tucker-FFT MVM time.

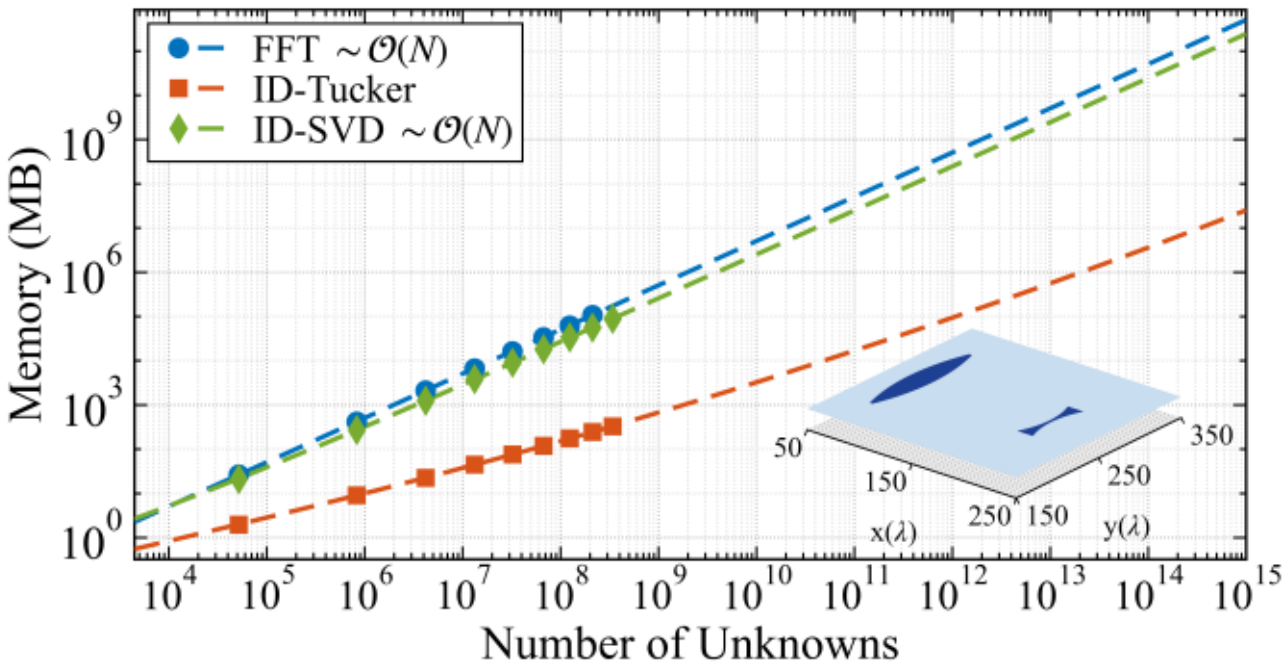

Fig. 19. Memory requirements for optical lens configurations with increasing sizes. ID-Tucker-FFT follows $\mathcal{O}(N^{0.75})$, while ID-SVD-FFT and FFT follow $\mathcal{O}(N)$.

Furthermore, per-iteration time and memory requirements are as shown in Figs. 18 and 19, respectively. These results show that ID-Tucker-FFT requires up to 12× less MVM time and 434× less memory compared to FFT. Also, compared to ID-SVD-FFT, it requires up to 270× less memory and 5.5× less MVM time. Fig. 18(b) shows that the ID–Tucker–FFT MVM time of this sparse geometry grows nearly as $\mathcal{O}(N \log N)$ up to $N \approx 10^7$, since only a few admissible pairs of non-empty groups exist, and follows the $\mathcal{O}(N^{1.5})$ of (10) beyond.

Therefore, for a highly sparse case, ID-Tucker-FFT allows for significant saving in MVM time compared with FFT, as it only involves non-empty group pairs in MVM. Moreover, ID-Tucker-FFT allows for significant memory saving compared with ID-SVD-FFT due to Tucker’s ability to exploit redundancy in higher dimensional space.

### b. *Multiscale Discretization*

A key advantage of the ID–Tucker–FFT method over the FFT-only scheme is its ability to handle domains containing regions of different pixel sizes, i.e., multiscale discretization. As noted in Section II, the FFT scheme requires a single uniform grid spanning the entire computational domain; as two scattering regions are placed farther apart, this grid must expand to cover the full bounding box, leading to rapidly growing memory and computation time. ID–Tucker–FFT, by contrast, operates only on non-empty groups and is therefore insensitive to the inter-region separation distance. To demonstrate this capability, we consider a test configuration consisting of two dielectric objects: a fine-mesh region of $N_{fine} \approx 639{,}411$ cells and a coarse-mesh region of $N_{coarse} \approx 159{,}862$ cells, giving a total of $N \approx 799{,}273$ active unknowns for the ID-Tucker-FFT and ID-SVD-FFT solvers. The inter-region separation is varied from approximately $2.46\lambda$ to $5{,}529.34\lambda$. For the FFT solver, the bounding domain must be discretized at the finer resolution, so the uniform reference grid grows from $2{,}262 \times 904$ to $2{,}262 \times 443{,}054$ pixels as the separation increases. Figs. 20–22 compare the total solve time, total operator memory, and setup time of the three methods as a function of inter-region separation.

As shown in Fig. 20, ID–Tucker–FFT total solve time ranges from approximately 732 to 1,262 s across all separations, while FFT total solve time grows from 871 s to 573,000 s and ID–SVD–FFT total solve time ranges from approximately 1,212 to 2,006 s. The dashed segment marks separations where a full FFT solve was impractical because of the long runtime.

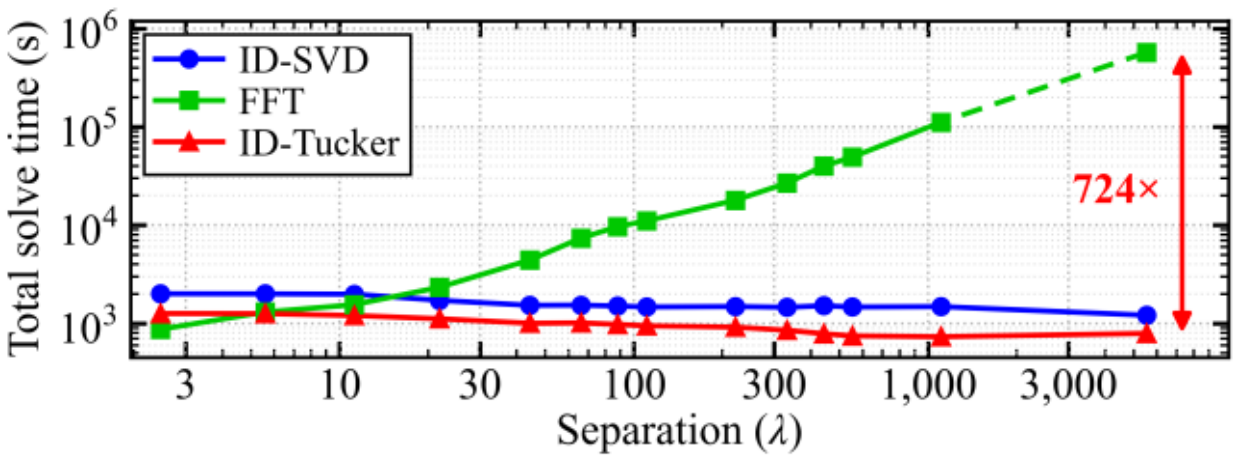

Fig. 20. Total solve time for the multiscale two-region configuration as a function of inter-region separation.

As seen in Fig. 21, ID–Tucker–FFT total operator memory stays within approximately 10.6–17.0 MB throughout, whereas FFT total operator memory grows from 130 MB to 60.1 GB (a 474× increase), and ID–SVD–FFT decreases from approximately 314 MB to 143 MB. FFT operator memory grows substantially as the expanding uniform domain requires a larger circulant matrix.

As seen from Fig. 22, ID–Tucker–FFT setup time remains nearly constant at approximately 4.17–4.68 s across all separations, while FFT setup time grows from 8.41 s to 4,239 s as the bounding uniform grid expands with increasing separation. ID–SVD–FFT setup time also remains roughly constant at approximately 7.84–8.38 s.

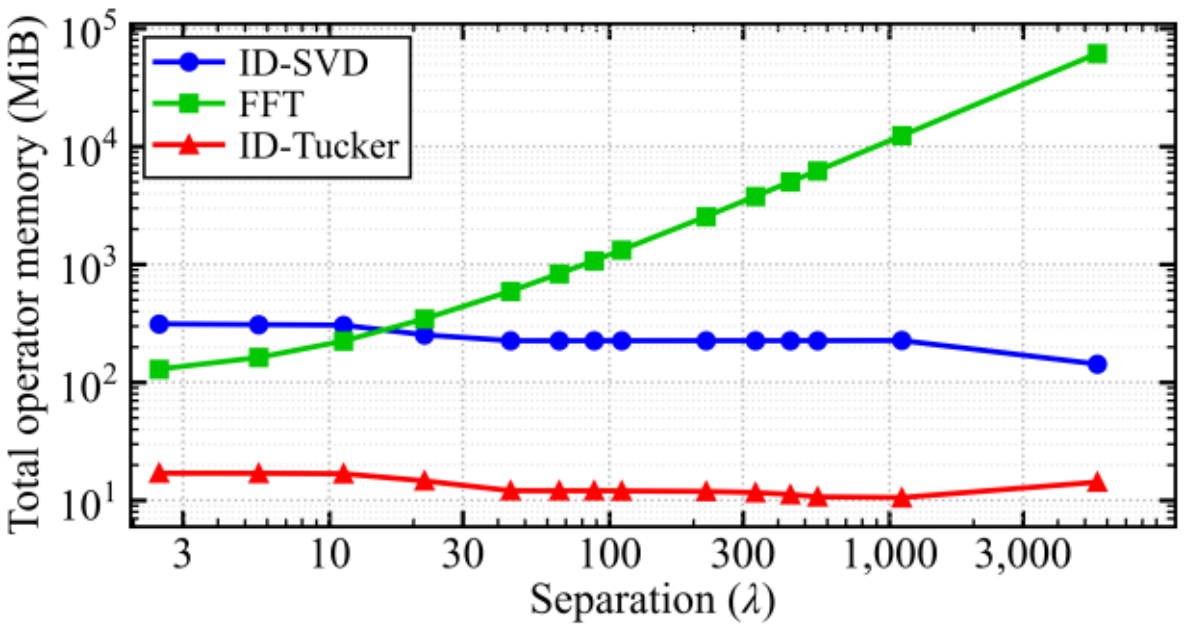

Fig. 21. Total operator memory for the multiscale two-region configuration with increasing inter-region separations.

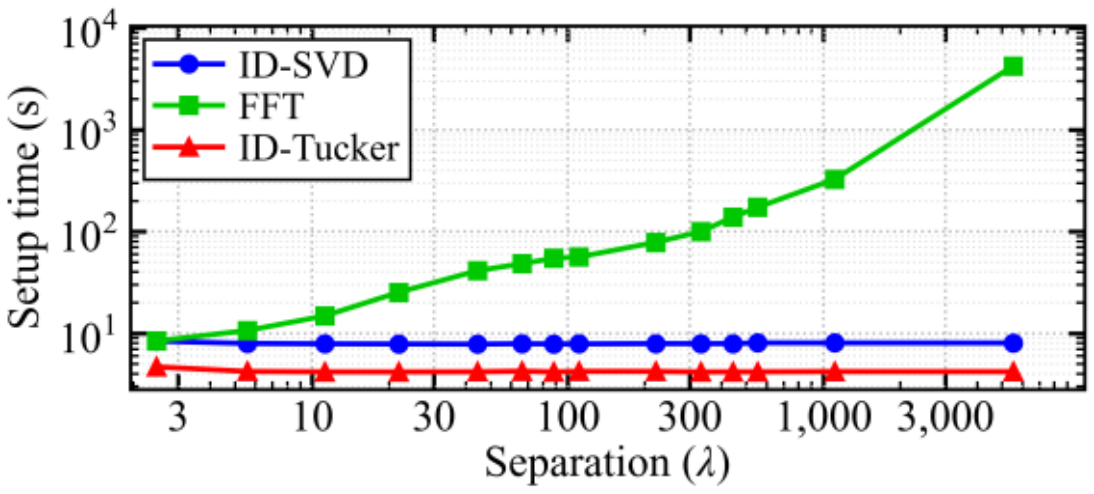

Fig. 22. Setup time for the multiscale two-region configuration as a function of inter-region separation.

Figs. 20–22 collectively demonstrate that the FFT scheme’s memory and computation time grow dramatically as the two regions are moved farther apart, because a larger uniform grid must be maintained to cover the full bounding domain. In contrast, ID–Tucker–FFT exhibits nearly constant total solve time and memory across all tested separations, since its costs depend only on the number and distribution of non-empty cells, not on the domain extent. Specifically, at the largest tested separation of approximately $5{,}529.34\lambda$, ID–Tucker–FFT is approximately 724× faster in total solve time and reduces operator memory by approximately 4,310× compared with the FFT reference. Compared to ID–SVD–FFT, ID–Tucker–FFT is approximately 1.53× faster in total solve time and requires approximately one tenth of the operator memory.

## F. *Indoor Channel Characterization*

As a final large-scale validation, the proposed ID–Tucker–FFT solver is applied to channel characterization within a realistic indoor environment. The simulated geometry corresponds to the floorplan of one section in the Electrical and Electronic Engineering (EEE) department building at Nanyang Technological University, as shown in Fig. 23. The computational domain covers a two-dimensional area of approximately 30 m × 16 m, excited at Wi-Fi signal frequency $f = 2.4$ GHz (free-space wavelength $\lambda \approx 0.125$ m). The floor is pixelized with a grid resolution $\lambda/25 = 5$ mm, enabling a detailed representation of all walls, doors, and glass partitions. The floorplan consists of multiple corridors and rooms constructed from different dielectric materials, including concrete walls with relative permittivity $\epsilon_r = 7.0 - 1.0j$, glass partitions with $\epsilon_r = 5.5 - 0.05j$, and wooden doors with $\epsilon_r = 2.5 - 0.15j$.

This problem represents a large-scale test case for full-wave solvers due to its spatial extent, high material heterogeneity, and strong sparsity. The floorplan is embedded in a uniform grid of $6000 \times 3200$ pixels ($N_t = 19.2$ million), of which $N \approx 1.9$ million pixels are occupied by the walls, doors, and glass partitions and constitute the unknown; the FFT scheme is applied on the bounding rectangle of the floorplan. This example also demonstrates the applicability of the solver to inhomogeneous media, since the off-diagonal entries of $\bar{\bar{\mathbf{Z}}}$ in (4) do not depend on the permittivity, the compressed operator is independent of the material distribution, and the three materials enter only through the diagonal entries. The performance of the FFT, ID–SVD–FFT, and ID–Tucker–FFT solvers is compared in terms of setup time, matrix–vector multiplication time, total GMRES solution time, and memory requirement. The results are summarized in Table II, and the resulting total E-field obtained via the proposed solver is shown in Fig. 24. Beyond the performance comparison, the computed field map provides site-specific propagation information, the field is strongest in the room containing the source, propagates along the adjacent corridor, which acts as an overmoded guide, and is progressively attenuated by the lossy concrete walls when penetrating into the other rooms, while the multiple reflections give rise to pronounced standing-wave patterns, i.e., small-scale fading.

As shown in Table II, the ID–Tucker–FFT solver significantly outperforms the other two methods across all performance metrics. The setup time of the proposed solver is reduced by approximately 11× compared to FFT and 5.5× compared to ID–SVD–FFT. The matrix–vector multiplication time is reduced by approximately 4.8× relative to FFT and 5.3× relative to ID–SVD–FFT. Most notably, the total GMRES solution time is reduced by approximately 3.8× compared to FFT and 4.1× compared to ID–SVD–FFT. In terms of memory usage, the ID–Tucker–FFT solver requires only 18.9 MB, compared to 1,226.4 MB for the FFT solver and 995.2 MB for ID–SVD–FFT. This corresponds to a 65× memory reduction relative to FFT and a 52× memory reduction relative to ID–SVD–FFT. We note that for all methods a single vector has a memory requirement of 29.2 MB, to represent the incident field in the dielectric pixels.

TABLE II
FULL-WAVE SOLVER PERFORMANCE COMPARISON FOR METHODS

| | ID-Tucker-FFT | ID-SVD-FFT | FFT |
| --- | --- | --- | --- |
| Setup Time (s) | 4.5 | 25.0 | 52.3 |
| Multiplication Time (s) | 1.39 | 7.38 | 6.79 |
| Solver Time (s) | 6801.2 | 28273.0 | 26138.9 |
| Memory (MB) | 18.9 | 995.2 | 1,226.4 |

These results highlight the importance of the proposed higher-order Tucker compression scheme for large-scale electromagnetic analysis. By storing a compact set of Tucker cores and factor matrices for admissible interactions and reusing them across the domain, the proposed ID–Tucker–FFT solver enables efficient full-wave simulation of realistic indoor propagation scenarios that are otherwise prohibitively expensive using conventional methods. Overall, this example demonstrates that the proposed ID–Tucker–FFT framework can handle real-world, building-scale electromagnetic problems discretized with tens of millions of pixels and millions of unknowns, even with a single-level implementation.

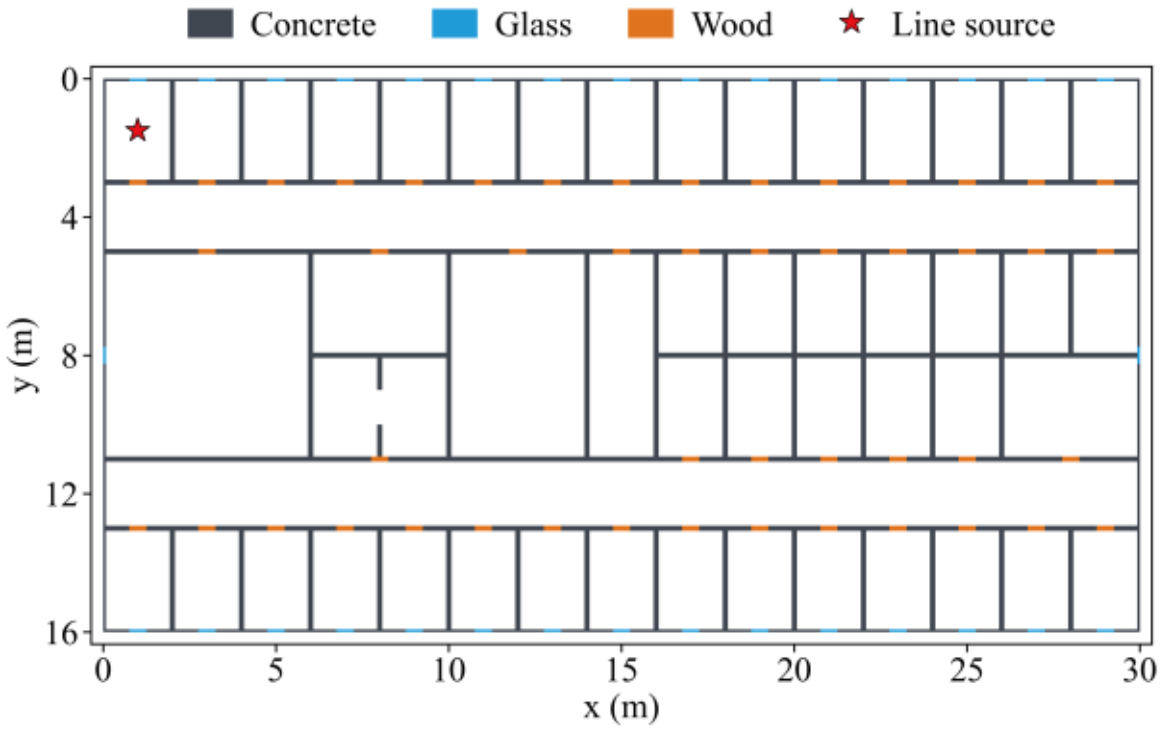

Fig. 23. Geometry for floorplan.

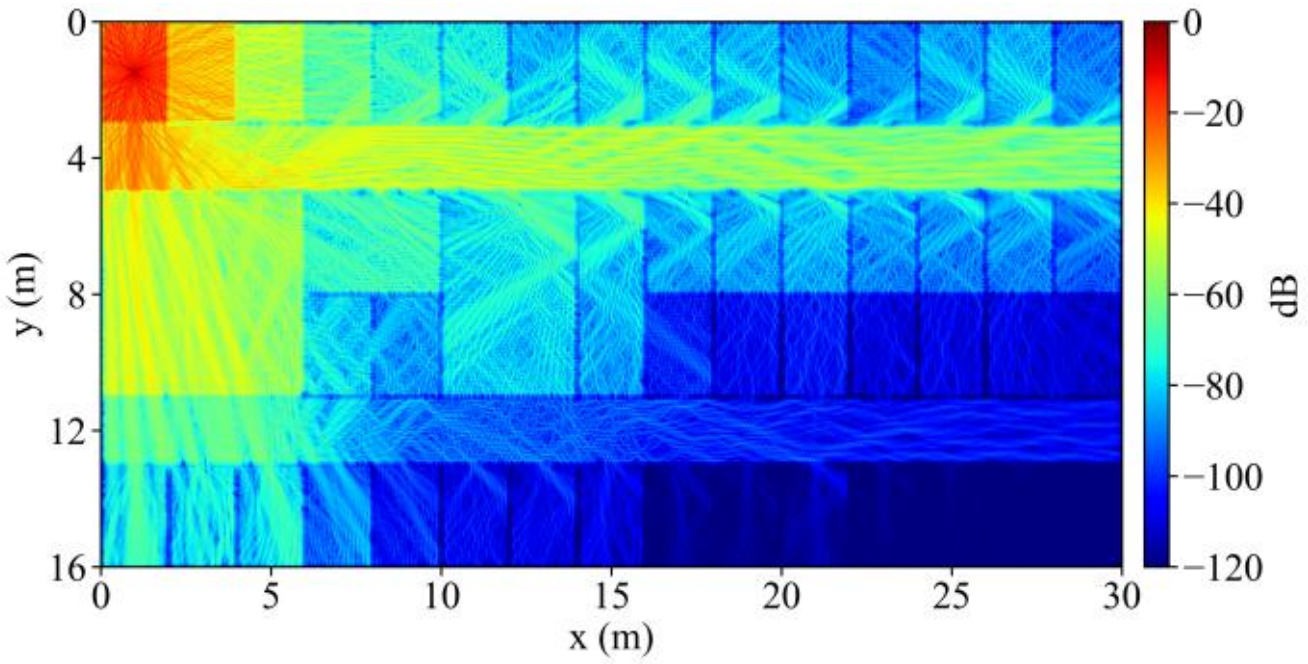

Fig. 24. $|E_{tot}|$, the logarithmic magnitude of the total E-field distribution across the floor.

## IV. CONCLUSION

This paper presented an ID–Tucker–FFT accelerated VIE solver for 2D $\mathrm{TM_z}$ scattering problems. The method partitions the geometry into admissible and inadmissible blocks. The former are compressed via ID-Tucker factorization, enabling MVMs in the ID-Tucker compressed format, while MVMs involving the latter are evaluated via FFTs. The resulting ID–Tucker–FFT method exhibits asymptotic $\mathcal{O}(N)$ setup time and memory requirement for fully occupied domains, with only $\mathcal{O}(N^{0.5})$ setup time and sublinear $\mathcal{O}(N^{0.75})$ memory growth in practical regimes, as well as an $\mathcal{O}(N^{1.5})$ MVM time complexity. Validation against a Mie-series solution, along with full-dielectric and photonic-crystal benchmarks, confirms the accuracy and efficiency of the proposed method. These results position ID–Tucker–FFT as a scalable and accurate framework for high-frequency 2D $\mathrm{TM_z}$ scattering problems. The multilevel extension of the proposed scheme, which can achieve an $\mathcal{O}(N \log N)$ MVM time complexity, is currently being studied. As in other FFT-based VIE solvers, the present method relies on a uniform pixelization of the structure, which requires fine grids to represent curved boundaries accurately; this limitation can be alleviated by the multiscale discretization demonstrated in Section III.E.